\documentclass[10pt,a4paper]{article}
\usepackage[T1]{fontenc}
\usepackage[utf8]{inputenc}
\usepackage[hmargin=23mm,top=21mm,bottom=23mm,footskip=12mm]{geometry}
\usepackage{amsmath,amssymb,amsthm}
\usepackage{mathpazo,bm}
\usepackage{microtype}
\usepackage{graphicx,booktabs,tabularx}
\usepackage{xcolor,caption,needspace}
\usepackage[numbers,square,sort&compress]{natbib}
\usepackage[unicode,bookmarksnumbered,bookmarksopen=false]{hyperref}

\definecolor{ink}{HTML}{152A43}
\definecolor{linkblue}{HTML}{0066FF}
\hypersetup{colorlinks=true,linkcolor=linkblue,citecolor=linkblue,urlcolor=linkblue,
  pdftitle={Sharp Bounds for Binary Quantum Readout and the Nyquist--Planck Information-Capacity Hypothesis},pdfauthor={Fangzhou Jin}}
\makeatletter
\let\paper@citenum\NAT@citenum
\def\NAT@citenum{\color{linkblue}\paper@citenum}
\makeatother

\NewCommandCopy{\paperEqref}{\eqref}
\RenewDocumentCommand{\eqref}{m}{\textcolor{linkblue}{\paperEqref{#1}}}
\AtBeginDocument{%
  \setlength{\abovedisplayskip}{7.2pt plus 2pt minus 2pt}%
  \setlength{\belowdisplayskip}{7.2pt plus 2pt minus 2pt}%
  \setlength{\abovedisplayshortskip}{2pt plus 2pt}%
  \setlength{\belowdisplayshortskip}{5pt plus 2pt minus 1pt}%
}

\newcommand{\sectionprefix}{}
\newcommand{\sectionfont}{\fontsize{12.4}{15}\selectfont}
\makeatletter
\renewcommand{\@seccntformat}[1]{\sectionprefix\csname the#1\endcsname.\hspace{.5em}}
\renewcommand{\section}{\@startsection{section}{1}{\z@}%
  {-14pt plus -3pt minus -2pt}{6pt}%
  {\normalfont\color{ink}\bfseries\sectionfont\raggedright}}
\renewcommand{\subsection}{\@startsection{subsection}{2}{\z@}%
  {-10pt plus -2pt minus -2pt}{4pt}%
  {\normalfont\color{ink}\bfseries\fontsize{10.8}{13.5}\selectfont\raggedright}}
\makeatother
\newtheoremstyle{result}{7pt plus 2pt minus 2pt}{6pt plus 2pt minus 2pt}
  {\itshape}{}{\color{ink}\bfseries}{.}{.5em}{}
\theoremstyle{result}
\newtheorem{Hypothesis}{Hypothesis}
\newtheorem{Theorem}{Theorem}

\newcommand{\tableformat}{\small\centering\renewcommand{\arraystretch}{1.20}}
\newcommand{\declaration}[2]{\par\addvspace{4.5pt}\noindent
  \textbf{\color{ink}#1:} #2\par}

\newcommand{\dd}{\mathrm{d}}
\newcommand{\ii}{\mathrm{i}}
\newcommand{\E}{\mathbb{E}}
\newcommand{\ket}[1]{\lvert #1\rangle}
\newcommand{\bra}[1]{\langle #1\rvert}
\newcommand{\ov}[2]{\langle #1\mid #2\rangle}
\newcommand{\Hb}{H_{\mathrm b}}
\newcommand{\Hc}{H_{\mathrm c}}
\newcommand{\Ain}{A_{\mathrm{in}}}
\newcommand{\cbin}{c_{\mathrm b}}
\newcommand{\creset}{c_{\mathrm r}}
\newcommand{\cfair}{c_{\mathrm f}}
\newcommand{\Cp}{C_{\mathrm{port}}}
\newcommand{\Kubo}{\mathcal K}
\newcommand{\tc}{\tau_{\mathrm{corr}}}
\newcommand{\given}{\,\vert\,}
\newcommand{\Ezero}{\mathbb{E}_{Q}}
\newcommand{\ath}{\operatorname{artanh}}
\newcommand{\phist}{\theta_*}
\newcommand{\thr}{\theta_{\mathrm r}}
\newcommand{\norm}[1]{\left\lVert#1\right\rVert}

\title{Sharp Bounds for Binary Quantum Readout and the Nyquist--Planck Information-Capacity Hypothesis}
\author{Fangzhou Jin\textsuperscript{*}}
\date{}
\newcommand{\ContactLine}{Correspondence: \href{mailto:fzjin@ustc.edu}{fzjin@ustc.edu}}
\makeatletter
\renewcommand{\maketitle}{%
  \begingroup\centering
  {\color{ink}\bfseries\fontsize{18}{20.5}\selectfont\@title\par}
  \vspace{10pt}
  {\fontsize{12}{14}\selectfont\@author\par}
  \vspace{4pt}
  {\small Basic Science Department, Wuchang Shouyi College, Wuhan 430064, China\par
  \textsuperscript{*}\,\ContactLine\par}
  \endgroup}
\makeatother

\begin{document}
\maketitle
\vspace{9pt}
{\color{ink!55}\hrule height .5pt}
\vspace{9pt}
\begingroup
\linespread{1.06}\selectfont
\leftskip=1em \rightskip=1em
\noindent\textbf{\color{ink}Abstract.}\enspace Quantum nondemolition (QND) measurements read a fixed binary observable repeatedly or continuously. How much interaction is required? Here we bound readout by mean action (the centered coupling's integrated energy dispersion in units of $\hbar$) plus stored apparatus action. Finite adaptive protocols with quantum memory yield at most 0.92986 nats per unit action, attained by one spin at 1.06\% error. Under half-unit fresh-probe caps, current-prior calibration reads a fair bit optimally within two rounds (zero error at action 0.92435), whereas every-prior calibration makes the round count diverge as error vanishes. Over a short interval $\delta$, matching a Gaussian current's information rate costs $O(\delta)$ action, while reproducing both conditional increment laws costs $\Theta(\sqrt{\delta})$. These bounds provide testable benchmarks for spin and resonator readout. Resolving the Nyquist--Planck hypothesis requires bounding all readouts of a fixed memoryless continuous device.\par
\vspace{4pt}
\small\noindent\textbf{\color{ink}Keywords:} quantum measurement; mutual information; quantum speed limits; binary state discrimination; quantum memory; continuous readout\par
\endgroup
\vspace{9pt}
{\color{ink!55}\hrule height .5pt}

\begingroup\linespread{1.085}\selectfont
\section{Introduction}\label{sec:intro}

A neighboring sensor spin can repeatedly read an electron spin in silicon quantum dots~\cite{Yoneda2020}, and a stream of atoms can count microwave photons in a cavity~\cite{Guerlin2007}. In the quantum nondemolition (QND) regime, the measured observable stays fixed during observation~\cite{Braginsky1980,Bauer2013}. How much interaction does a probe sequence need to reveal a hidden bit?

A single probe spin separates encoding a signal from detecting it. Start the spin at the north pole and rotate it clockwise or counterclockwise about the $y$ axis depending on a fair bit. After a quarter turn, the conditional states sit opposite on the equator, where an $x$-basis measurement reads the bit error-free. A second quarter turn brings both branches to the south pole and erases the signal. Left isolated at the equator, the spin can instead be read hours later with the interaction off.

Writing distinguishability into a probe and reading it out are therefore distinct stages. Quantum speed limits (QSLs) bound pure-state evolution by energy dispersion~\cite{Anandan1990,Deffner2017} and orthogonalization by mean energy above the ground state~\cite{Margolus1998,Levitin2009}, with partial-overlap extensions~\cite{Giovannetti2003}. Later work extended QSLs to monitored states~\cite{Garcia2019}, observables~\cite{Garcia2022}, measurement probabilities and durations~\cite{Budiyono2026,Shettell2023}, entropy and coherence~\cite{Mohan2022}, and bipartite correlations~\cite{Pandey2023}.

The maximum information from two given pure states is known~\cite{Levitin1995,Katz2024}. Here we ask how much interaction is needed to generate distinguishable states with adaptive couplings or quantum memory. Our resource is the time-integrated dispersion of the centered QND interaction, complementing limits on logical operations~\cite{Lloyd2000} and storage or thermodynamics~\cite{Bekenstein1990,Deffner2020}.

Theorem~\ref{thm:memory} tracks distinguishability across record and apparatus via one joint angle, giving the sharp yield per unit mean action and the cost of reproducing a Gaussian increment (Theorem~\ref{thm:law}). For a fair bit and fresh probes, Theorem~\ref{thm:decision} solves the error--action trade-off under two half-unit pulse caps ($a \leq 1/2$), motivated by the sampling threshold $\Kubo = \Omega\tc \leq 1/4$. Current-prior calibration lets an informative outcome unlock a stronger second pulse (at most two rounds); every-prior calibration fixes the angle cap and makes the round count diverge as error vanishes.

Section~\ref{sec:port} formulates the framework and the Nyquist--Planck hypothesis~\cite{Jin2026v2}. Sections~\textcolor{linkblue}{\ref{sec:single}--\ref{sec:adaptive}} prove self-contained finite-protocol bounds, and Section~\ref{sec:continuous} connects them to continuous limits, Gaussian simulation, and sequential readout.

\endgroup
\Needspace{7\baselineskip}
\section{Theoretical Framework and the Nyquist--Planck Hypothesis}\label{sec:port}

\subsection{Binary Quantum Nondemolition Readout and Port Capacity}\label{sec:bit}

Prepare a source spin in a $\sigma_z$ eigenstate with fixed hidden label $X \in \{+1,-1\}$, accessible to the receiver only through probes. Let $R_t$ collect all measurement outcomes and receiver-known random choices up to time $t$, updating the posterior $p_t = \Pr(X=+1\given R_t)$~\cite{Bouten2007,Barchielli2008}. At a given history write $p = p_t$, with conditional mean $m = 2p-1$ and standard deviation $w = w(p) = 2\sqrt{p(1-p)}$, which drops from $1$ for a fair bit to $0$ at certainty.

Measuring extracted information in nats with natural logarithms ($0\ln 0 = 0$)~\cite{Lema2026}, the conditional mutual information gain over $[s,t]$ is
\begin{equation}\label{eq:gain}
 I_{s,t} = I(X; R_t\given R_s) = \E\big[\Hb(p_s) - \Hb(p_t)\big],
 \qquad \Hb(p) = -p\ln p - (1-p)\ln(1-p).
\end{equation}
Individual surprising outcomes can temporarily raise posterior entropy, while the average gain $I_{s,t}$ is always nonnegative.

Call the source--receiver interface a \emph{port}, fixed by the apparatus boundary, incoming probes, coupling, time scales, and allowed measurements. At history $R_t = r$, define the instantaneous rate of a causal readout $\mathcal{M}$ and the port capacity by
\begin{equation}\label{eq:rate}
 \gamma_{\mathcal M}(t,r) = \limsup_{\delta\downarrow 0}
 \frac{I_{\mathcal M}(X; R_{t+\delta}\given R_t = r)}{\delta},
 \qquad \Cp(t,r) = \sup_{\mathcal M} \gamma_{\mathcal M}(t,r).
\end{equation}
The history, prior, and coupling calibration are fixed across readouts. Taking the upper limit first evaluates each fixed causal strategy instead of optimizing a separate strategy per window $\delta$. Single-measurement optimization gives accessible information~\cite{Fuchs1994,Pauwels2025}, whereas here feedback acts repeatedly on one fixed label without block coding~\cite{Shannon1948,Schumacher1997,Holevo1998}.

\subsection{Centered Interaction Hamiltonian and Dynamical Action}\label{sec:scale}

Let the apparatus include all active probes and quantum memory. A QND coupling $\hbar\sigma_z\otimes G$ preserves $X$ and generates conditional Hamiltonians
\begin{equation}\label{eq:ham}
 H_\pm(u) = H_0(u) \pm \hbar G(u),
\end{equation}
where the common drive $H_0$ and Hermitian coupling $G$ may depend on past readings and need not commute at different times (for example, $G = \chi n$ in dispersive cavity readout~\cite{Blais2004}). Finite protocols assume a finite-dimensional apparatus with piecewise continuous Hamiltonians.

For a fresh pure probe $\ket{\psi}$ with $H_0 = 0$ and constant $G$, a pulse of duration $T$ gives $\ket{\psi_\pm} = e^{\mp\ii GT}\ket{\psi}$, with squared overlap and mixed-state purity loss ($\bar{\rho} = p\ket{\psi_+}\!\bra{\psi_+} + (1-p)\ket{\psi_-}\!\bra{\psi_-}$) expanding as
\begin{equation}\label{eq:split}
 |\ov{\psi_+}{\psi_-}|^2 = |\bra{\psi}e^{2\ii GT}\ket{\psi}|^2 = 1 - 4(\Delta G)^2 T^2 + O(T^4),
\end{equation}
\begin{equation}\label{eq:purity}
 1 - \operatorname{Tr}\bar{\rho}^2 = 2p(1-p)\big(1 - |\ov{\psi_+}{\psi_-}|^2\big) = 2(w\Delta G\,T)^2 + O(T^4).
\end{equation}
The mean of $G$ shifts only phases, so short-time distinguishability is governed by the frequency $w\Delta G$.

For correlated conditional apparatus states $\rho_\pm$, let $\langle\cdot\rangle$ denote expectation in the joint state with diagonal blocks $p\rho_+$ and $(1-p)\rho_-$, and put $\bar{G} = \langle G\rangle$. Suppressing identities, the coupling splits as
\begin{equation}\label{eq:splitH}
 \sigma_z\otimes G = (\sigma_z - m)\otimes(G - \bar{G}) + mG + \bar{G}\sigma_z - m\bar{G}.
\end{equation}
Here $mG$ drives both branches identically and the last two terms generate only global or relative phases. Only the first term couples fluctuations of the source and apparatus to separate the two states. Define the centered interaction and its angular-frequency dispersion by
\begin{equation}\label{eq:center}
 \Hc = \hbar(\sigma_z - m)\otimes(G - \bar{G}),
 \qquad \Omega = \frac{\Delta\Hc}{\hbar} = \frac{\sqrt{\langle\Hc^2\rangle - \langle\Hc\rangle^2}}{\hbar}.
\end{equation}
Whenever $\rho_+ = \rho_-$ (pure or mixed), this reduces to $\Omega = w\Delta G$. For correlated states with branch means $\mu_\pm = \operatorname{Tr}(\rho_\pm G)$, the mean $\langle\Hc\rangle/\hbar = w^2(\mu_+ - \mu_-)/2$ can be nonzero, so centering the variance removes any trivial offset. Evaluating $\Omega(u,R_u)$ pathwise (taking right limits at control switches), we define the dimensionless mean interaction action by
\begin{equation}\label{eq:action}
 A_{s,t} = \E\!\left[\int_s^t \Omega(u,R_u)\,\dd u\right] = \int_s^t \E[\Omega(u,R_u)]\,\dd u.
\end{equation}
Dispersion $\hbar/T$ sustained over duration $T$ costs one action unit even with zero energy exchange. Because $\Omega$ scales with $w$, the same fresh spin pulse costs $60\%$ as much at $p = 0.1$ ($w = 0.6$) as at $p = 1/2$. This tracks the differential interaction, separate from preparation, common drives, amplification, and reset~\cite{Landauer1961,Sagawa2009}.

\begin{table}[!htbp]
\caption{Principal symbols and conventions used throughout the paper.}\label{tab:notation}
\tableformat
\setlength{\tabcolsep}{4pt}
\begin{tabularx}{\linewidth}{@{}>{\raggedright\arraybackslash}p{2.85cm}>{\raggedright\arraybackslash}X>{\raggedright\arraybackslash}p{4.3cm}@{}}
\toprule
\textbf{Symbols} & \textbf{Definition} & \textbf{Meaning / Units}\\
\midrule
$X;\ p,\ m,\ w$ & $X\in\{\pm1\}$;\ $p=\Pr(X{=}+1\given R_t)$;\ $m=2p{-}1$;\ $w=2\sqrt{p(1{-}p)}$ & Label, mean, uncertainty\\
$\Hb(p),\ F(w)$ & Binary entropy;\ $F(w)=\Hb\big((1-\sqrt{1-w^2})/2\big)$ & Conditional entropy (nats)\\
$I_{s,t},\ D(w,\theta),\ J(\theta)$ & $I(X;R_t\given R_s)$;\ $F(w)-F(w\cos\theta)$;\ $D(1,\theta)$ & Information gain (nats)\\
$\Hc,\ \Omega$ & $\hbar(\sigma_z-m)\otimes(G-\bar G)$;\ $\Delta\Hc/\hbar$ & Centered term, rate ($\mathrm{s}^{-1}$)\\
$A_{s,t},\ \Ain(s),\ A_2$ & $\E[\int_s^t\Omega\,\dd u]$;\ $\tfrac12\E[w(p_s)\theta_s]$;\ $\int_0^T\sqrt{\E_P[\Omega^2]}\,\dd u$ & Mean, stored, RMS action\\
$B(u),\ v,\ \tc,\ g_{\max}$ & $\tfrac12\langle\{\delta G(u),\delta G(0)\}\rangle$;\ $B(0)$;\ $\int B\,\dd u/(2v)$;\ half-range & Covariance, time, peak $G$\\
$\Kubo,\ \eta,\ \kappa;\ b,\ \theta,\ a$ & $\Omega\tc$, efficiency, $2v\tc$;\ $gT$, $\arccos|\ov{\psi_+}{\psi_-}|$, $w\theta/2$ & Sampling and spin variables\\
$\cbin,\ \creset,\ \cfair$ & $0.92986$, $0.84420$, $0.83236$ & Sharp bounds (nat/action)\\
\bottomrule
\end{tabularx}
\end{table}

\subsection{Probe Correlation Time and Weak-Response Gaussian Calibration}\label{sec:gaussian}

For a stationary probe stream with fluctuations $\delta G = G - \langle G\rangle$, the symmetrized covariance~\cite{Clerk2010}
\begin{equation}\label{eq:cov}
 B(u) = \tfrac{1}{2}\langle\{\delta G(u), \delta G(0)\}\rangle, \qquad
 v = B(0), \qquad 2\tc = \frac{1}{v}\int_{-\infty}^{\infty} B(u)\,\dd u
\end{equation}
defines an effective duration $2\tc$ (with finite positive $v$ and $\tc$, and $\Omega = w\sqrt{v}$ for fresh probes). For independent square pulses of duration $T$ with $H_0 = 0$, constant $G$, and uniformly randomized time origin~\cite{Ciccarello2022}, $B(u)$ equals $v$ times the same-pulse probability:
\begin{equation}\label{eq:triangle}
 B(u) = v(1 - |u|/T)_+, \qquad 2\tc = T,
\end{equation}
where $x_+ = \max(x,0)$.

Measuring an exit observable $M$ centered by its input mean and scaled by $\Delta M > 0$ gives a normalized output $Y_{\rm p}$ satisfying
\begin{equation}\label{eq:response}
 \E[Y_{\rm p}\given X] = XT\,\frac{\ii\langle[G,M]\rangle}{\Delta M} + O(T^2),
 \qquad |\langle[G,M]\rangle| \leq 2\sqrt{v}\,\Delta M.
\end{equation}
Cauchy--Schwarz yields the inequality, with equality when $\delta M\sqrt{\rho}$ and $\delta G\sqrt{\rho}$ are purely imaginary multiples for input state $\rho$. Writing the nonnegative slope as $2\sqrt{\eta v}$ defines the efficiency $0 \leq \eta \leq 1$, which reaches $\eta = 1$ for a $+z$-polarized spin coupled via $\tau_y$ and measured along $\tau_x$.

Continuous weak measurements~\cite{Jacobs2006,Gambetta2008} are standardly modeled by the Gaussian current
\begin{equation}\label{eq:gauss}
 \dd Y = 2\sqrt{\eta\kappa}\,X\,\dd t + \dd W,
\end{equation}
where $W$ is an independent standard Wiener process. Dividing the increment over duration $T$ by $\sqrt{T}$ yields unit noise variance and conditional mean $2X\sqrt{\eta\kappa T}$. For $\eta > 0$, matching this mean to Eq.~\eqref{eq:response} fixes
\begin{equation}\label{eq:calib}
 \kappa = vT = 2v\tc,
\end{equation}
a convention we retain at $\eta = 0$. This linear calibration matches only the mean response and leaves higher output moments free.

\subsection{The Nyquist--Planck Information-Capacity Hypothesis}\label{sec:np}

Over an infinitesimal window $\delta$ at constant drift, the normalized current increment has unit noise variance and signal variance $4\eta\kappa w^2\delta$. In the small-signal limit, the mutual information equals half this ratio~\cite{Guo2005}, recovering Duncan's identity~\cite{Duncan1970} after averaging over histories. By Eq.~\eqref{eq:calib}, the local rate is
\begin{equation}\label{eq:kubo}
 \gamma_{\mathcal M} = 2\eta\kappa w^2 = 4\eta\Kubo\Omega, \qquad \Kubo = \Omega\tc.
\end{equation}
At unit efficiency ($\eta = 1$), the factor $4\Kubo$ reaches unity precisely when a square pulse of duration $2\tc$ expends half a unit of action. A port is \emph{memoryless at a history} if all systems accessible to future readout, including registers, delay lines, and future probes, share identical conditional states for $X = \pm 1$, so that new signal enters only through Eq.~\eqref{eq:ham}.

\Needspace{6\baselineskip}
\begin{Hypothesis}[Nyquist--Planck information capacity]\label{hyp:np}
Fix a port calibrated by Eq.~\eqref{eq:cov}. At every history where it is memoryless and satisfies $\Kubo = \Omega\tc \leq 1/4$, the readout rates in nats per second obey
\begin{equation}\label{eq:np}
 0 \leq \gamma_{\mathcal M} \leq \Cp \leq \Omega = \frac{\Delta\Hc}{\hbar}.
\end{equation}
\end{Hypothesis}

The name pairs the correlation window $2\tc$ as a sampling period~\cite{Nyquist1928} with the Planckian scale $\Delta\Hc/\hbar$. Equation~\eqref{eq:kubo} motivates $\Kubo \leq 1/4$ and the unit ceiling in the Gaussian model, though $B(u)$ does not determine the output law of a general port. The cutoff holds pathwise at each history (including announced settings, on a common full-probability set), so one admissible readout above $\Omega$ would refute Hypothesis~\ref{hyp:np}.

\section{Single-Probe and Fresh-Probe Readout Bounds}\label{sec:single}

\subsection{Spin Readout Geometry and Helstrom-Optimal Gain}\label{sec:spin}

Prepare a probe spin in the $\tau_z$ eigenstate $\ket{0}$ and apply $H_0 = 0$, $G = g\tau_y$ ($g > 0$) for duration $T$. With $\tau_y\ket{0} = \ii\ket{1}$, the conditional states are
\begin{equation}\label{eq:spin}
 \ket{\psi_\pm} = \cos b\,\ket{0} \pm \sin b\,\ket{1}, \qquad b = gT.
\end{equation}
The shorter angle between the two Bloch vectors is $2\theta$, where the ray angle $\theta = \arccos|\cos 2b|$ peaks at $\pi/2$ when $b = \pi/4$ and returns to zero at $b = \pi/2$. Because $G$ has zero mean and variance $g^2$ on both branches, $\Omega = wg$. Along the first quarter turn,
\begin{equation}\label{eq:units}
 \underbrace{b = gT}_{\text{pulse area}}, \qquad
 \underbrace{\theta = 2b}_{\text{ray angle}}, \qquad
 \underbrace{a = wb = w\theta/2}_{\text{action}}, \qquad 0 \leq b \leq \pi/4.
\end{equation}

For two pure states, the Helstrom measurement diagonalizing $p\ket{\psi_+}\!\bra{\psi_+} - (1-p)\ket{\psi_-}\!\bra{\psi_-}$ simultaneously minimizes error probability~\cite{Barnett2009} and maximizes mutual information~\cite{Levitin1995,Katz2024}. On the first arc its Bloch axis is
\begin{equation}\label{eq:axis}
 \bm{n} = \frac{(\sin\theta, 0, m\cos\theta)}{d_\theta},
 \qquad d_\theta = \sqrt{1 - w^2\cos^2\theta}.
\end{equation}
For $d_\theta > 0$, outcome $y = \pm 1$ occurs with probability $(1 + ym/d_\theta)/2$, updates the conditional mean to $\E[X\given y] = yd_\theta$, and leaves the same posterior uncertainty $w(p_y) = w\cos\theta$ on every outcome of positive probability. At $p = 1/2$, this reduces to measuring $\tau_x$ with error $(1-\sin\theta)/2$. Expressing binary entropy as a function of uncertainty $u = w(p)$,
\begin{equation}\label{eq:Fentropy}
 F(u) = \Hb\!\left(\frac{1 - \sqrt{1-u^2}}{2}\right), \qquad F(w) = \Hb(p),
\end{equation}
yields the optimal gain $D(w,\theta)$ and its equal-prior value $J(\theta)$:
\begin{equation}\label{eq:D}
 D(w,\theta) = F(w) - F(w\cos\theta), \qquad
 J(\theta) = D(1,\theta) = \ln 2 - \Hb\!\left(\frac{1 - \sin\theta}{2}\right).
\end{equation}

\Needspace{8\baselineskip}
\subsection{Sharp Action Bound for a Single Readout}\label{sec:onebound}

\Needspace{5\baselineskip}
\begin{Theorem}[Single readout]\label{thm:one}
Fix $0 < p < 1$ and optimize over the common initial state, piecewise continuous Hamiltonians $H_0(u)$ and $G(u)$, and final measurement, conditioning on any pulse setting announced before the interaction. If every chosen pulse uses at most $a$ units of action, the maximum gain is
\begin{equation}\label{eq:single}
 I_{\max}(p,a) = D\big(w, \min\{2a/w, \pi/2\}\big),
\end{equation}
attained by a single spin. For $p \in \{0,1\}$, the gain is zero.
\end{Theorem}

\Needspace{7\baselineskip}
\begin{proof}
Let $\mu_\pm = \langle G\rangle_\pm$ and $V_\pm = \langle G^2\rangle_\pm - \mu_\pm^2$. Since $\sigma_z - m$ takes values $2(1-p)$ and $-2p$, the branch means of $\Hc/\hbar$ are $2(1-p)^2(\mu_+ - \mu_-)$ and $2p^2(\mu_+ - \mu_-)$, with variances $4(1-p)^2 V_+$ and $4p^2 V_-$. By the law of total variance, using $4p(1-p) = w^2$ and $(1-p)^2 - p^2 = -m$,
\begin{equation}\label{eq:variance}
 \Omega^2 = w^2\big[(1-p)V_+ + pV_- + m^2(\mu_+ - \mu_-)^2\big]
 \geq w^2\min(V_+, V_-).
\end{equation}
Subtracting $\langle\Hc\rangle^2$ removes $w^4(\mu_+-\mu_-)^2/4$ and is required whenever $\mu_+ \neq \mu_-$.

Purify any mixed input with an idle ancilla and extend the dynamics trivially on it, preserving all moments of $G$ and $\Omega$. Every measurement $\{E_y\}$ embeds as $\{E_y \otimes I\}$, so purifying can only raise the optimal gain and yields a valid upper bound. In the frame co-moving with the minus-branch propagator $U_-$, the plus state evolves under $U_-^\dagger(H_+ - H_-)U_- = 2\hbar U_-^\dagger G U_-$ at angular speed $2\sqrt{V_+}$~\cite{Wootters1981,Anandan1990}. Following the plus branch gives $2\sqrt{V_-}$, so almost everywhere
\begin{equation}\label{eq:speed}
 |\dot{\theta}| \leq 2\min(\sqrt{V_+}, \sqrt{V_-}) \leq 2\Omega/w.
\end{equation}
Because $p$ stays fixed until readout, every pulse setting satisfies $\theta \leq \min\{2a/w, \pi/2\}$.

For any POVM $\{E_y\}$ ($\sum_y E_y = 1$) on the purified space with $P_\pm(y) = \bra{\psi_\pm}E_y\ket{\psi_\pm}$ (integrals for continuous outcomes), Bayes' rule and Cauchy--Schwarz yield the Bhattacharyya bound~\cite{Fuchs1995}
\begin{equation}\label{eq:bh}
 \E_y w(p_y) = w\sum_y \sqrt{P_+(y)P_-(y)}
 \geq w\sum_y |\bra{\psi_+}E_y\ket{\psi_-}| \geq w\cos\theta.
\end{equation}
Setting $r = \sqrt{1-u^2}$ on $(0,1)$ and differentiating Eq.~\eqref{eq:Fentropy} gives
\begin{equation}\label{eq:Fprime}
 F'(u) = u\,\frac{\ath r}{r}, \qquad F''(u) = \frac{\ath r - r}{r^3} > 0,
\end{equation}
so $F$ is increasing and convex. Jensen's inequality gives $\E_y\Hb(p_y) \geq F(w\cos\theta)$, proving Eq.~\eqref{eq:single}. A single spin with $b = \min\{a/w, \pi/4\}$ measured along Eq.~\eqref{eq:axis} attains equality (and trivially for $\theta = 0$ with any measurement).
\end{proof}

\subsection{Fresh-Probe Calibration Rules and Sampling Bounds}\label{sec:resets}

In a \emph{reset round}, a fresh probe prepared identically for $X = \pm 1$ is measured once on exit and discarded~\cite{Brun2002}. Only classical outcomes survive to steer subsequent pulses or stopping times~\cite{DAnjou2016} across any finite number of rounds. For a square pulse with $H_0 = 0$ and constant $G$, both branches conserve the moments of $G$, so $\Omega = w\sqrt{v}$ and the action equals
\begin{equation}\label{eq:pulse}
 a = w\sqrt{v}\,T = 2\Kubo.
\end{equation}
The cutoff $\Kubo \leq 1/4$ thus imposes a half-unit cap $a \leq 1/2$ on each pulse. At equal priors ($w = 1$), since $F' \leq F'(1) = 1$, Eqs.~\eqref{eq:D} and~\eqref{eq:single} already yield
\begin{equation}\label{eq:simple}
 I \leq 1 - \cos\theta \leq \theta^2/2 \leq 2a^2 \leq a
 \qquad (p = 1/2,\ a \leq 1/2),
\end{equation}
strictly below unity on $(0, 1/2]$. Away from equal priors ($w < 1$), however, the action $a = w\theta/2$ of a given rotation angle $\theta$ shrinks in proportion to $w$. Enforcing the half-unit cap at the \emph{current} prior therefore allows larger rotations ($\theta \leq 1/w$), whereas enforcing it at \emph{every} prior caps $\theta \leq 1$. This distinction produces two sharp calibration bounds valid for arbitrary pulse shapes.

\Needspace{6\baselineskip}
\begin{Theorem}[Fresh probes]\label{thm:reset}
Consider any finite sequence of adaptive reset rounds. If each round obeys the half-unit cap at its current prior, then
\begin{equation}\label{eq:reset}
 I_{0,t} \leq \creset A_{0,t}, \qquad \creset = 0.8441965751\ldots.
\end{equation}
If the incoming state and pulse at each history must meet the half-unit cap at \emph{every} prior, then
\begin{equation}\label{eq:fair}
 I_{0,t} \leq \cfair A_{0,t}, \qquad \cfair = 2J(1) = 0.8323556434\ldots.
\end{equation}
Both constants are sharp over the allowed probes and initial priors.
\end{Theorem}

\Needspace{7\baselineskip}
\begin{proof}
Since generating angle $\theta > 0$ costs at least $w\theta/2$, Theorem~\ref{thm:one} bounds the per-round ratio by
\begin{equation}\label{eq:ratio}
 \frac{2D(w,\theta)}{w\theta} = \frac{2}{\theta}\int_{\cos\theta}^{1} F'(wu)\,\dd u,
\end{equation}
which increases in $w$ by convexity of $F$. Under current-prior calibration ($w\theta \leq 1$), choosing $w = \min(1, 1/\theta)$ yields
\begin{equation}\label{eq:R}
 R(\theta) =
 \begin{cases}
  2J(\theta)/\theta, & 0 < \theta \leq 1,\\
  2D(1/\theta, \theta), & 1 < \theta \leq \pi/2.
 \end{cases}
\end{equation}
Appendix~\ref{app:constants} shows that $R$ increases on $(0,1]$ and attains a unique maximum at $\thr \simeq 1.13439$, giving $\creset = R(\thr)$. A single spin with $gT = \thr/2$ and $w = 1/\thr$ attains this bound. Under every-prior calibration, evaluating Eq.~\eqref{eq:speed} at $p = 1/2$ enforces $\theta \leq 1$; Eq.~\eqref{eq:ratio} then selects $w = 1$, and $gT = 1/2$ attains $\cfair = 2J(1)$. Averaging and summing over rounds via the information chain rule and Eq.~\eqref{eq:action} completes the proof.
\end{proof}

At the maximizing biased priors $p_{\rm r} \simeq 0.26394$ and $1 - p_{\rm r}$, the larger rotation yields $0.42210$ nats for action $0.5$. The same pulse would cost $0.56719$ units at equal priors.

\subsection{Sensitivity to the Sampling Cutoff}\label{sec:cutoff}

Replacing $1/4$ by a general threshold $k > 0$ permits square-pulse action up to $2k$. Letting $\phist \simeq 1.36421$ maximize $2J(\theta)/\theta$ (Appendix~\ref{app:constants}), the two optimal ratios become
\begin{equation}\label{eq:curve}
\begin{aligned}
 \cfair(k) &= \frac{2J(\theta_k)}{\theta_k}, & \theta_k &= \min\{4k, \phist\},\\
 \creset(k) &= \max_{0 < \theta \leq \pi/2} \frac{2D(w_k, \theta)}{w_k\theta}, & w_k &= \min\{1, 4k/\theta\}.
\end{aligned}
\end{equation}
Both curves vary continuously across $k = 1/4$ and saturate at $\cbin$ once $k \geq \phist/4 \simeq 0.34105$. Because $\Kubo = w\theta/4$ on the first spin arc, reaching orthogonality ($\theta = \pi/2$) requires $k \geq \pi/8 \simeq 0.39270$ under every-prior calibration, compared with $k \geq w\pi/8$ at the current prior (only $0.23562$ at $p = 0.1$). Integrating $J''(\theta) = 1 - \theta^2 + O(\theta^6)$ twice gives $\cfair(k) = 4k - \tfrac{32}{3}k^3 + O(k^7)$, so at $k = 1/4$ the exact ratio is $0.83236$ against the Gaussian linear extrapolation $1.00$.

The current-prior ratio decays much more slowly at small $k$ because a strongly biased prior allows a rare, decisive outcome to swing the posterior at minimal action cost. For example, at $k = 0.05$, taking $gT = 0.44$ and $w = 0.1/0.44$ ($p \simeq 0.01308$) produces a positive outcome in only $0.79\%$ of trials yet lifts the posterior to $99.47\%$. Asymptotically, $\creset(k) \sim 4k\ln(1/k)$ as $k \downarrow 0$. Writing $q = 4k$, angles $\theta < q$ contribute $O(q)$. For $\theta \geq q$, Eq.~\eqref{eq:ratio} bounds the ratio by $\theta F'(q/\theta) \leq qF'(2q/\pi)/(2q/\pi) \sim q\ln(1/q)$ since $F'(u)/u$ decreases on $(0,1)$. At fixed $\theta > 0$, $F(u) \sim (u^2/2)\ln(1/u)$ yields the limit $(\sin\theta/\theta)^2$ after division by $q\ln(1/q)$, and letting $\theta \downarrow 0$ provides the matching lower bound.

\begin{table}[!htbp]
\caption{Effect of varying the cutoff $\Kubo \leq k$ on optimal gain-to-action ratios (nats per unit action). The Gaussian column evaluates $4\eta\Kubo$ at $\Kubo = k$ and $\eta = 1$.}\label{tab:cutoff}
\tableformat
\begin{tabular*}{\linewidth}{@{\extracolsep{\fill}}cccc@{}}
\toprule
\textbf{Cutoff $k$} & \textbf{Gaussian $4k$} & \textbf{Every prior $\cfair(k)$} & \textbf{Current prior $\creset(k)$}\\
\midrule
0.05 & 0.20 & 0.19867 & 0.36836\\
0.10 & 0.40 & 0.38933 & 0.54637\\
0.15 & 0.60 & 0.56398 & 0.67093\\
0.20 & 0.80 & 0.71448 & 0.76672\\
0.25 & 1.00 & 0.83236 & 0.84420\\
\bottomrule
\end{tabular*}
\end{table}

\Needspace{6\baselineskip}
\subsection{Covariance-Matched Probes and Unpolarized States}\label{sec:flags}

\begin{figure}[!htbp]
\centering
\includegraphics[width=\linewidth]{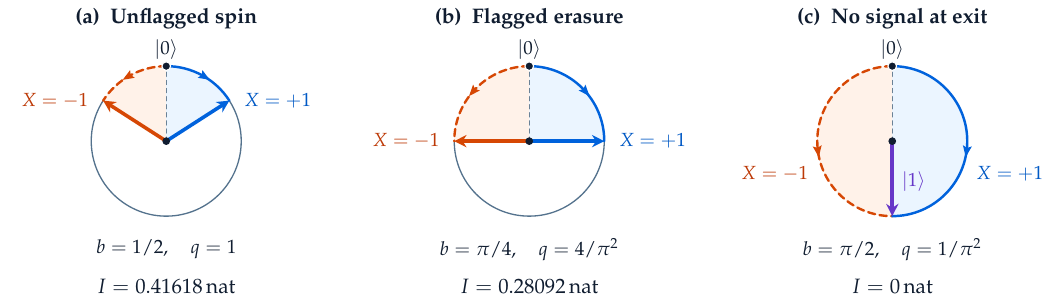}
\caption{Three probe protocols at equal priors sharing the same input covariance $B(u)$ and action $a = 1/2$. Active spins rotate along opposite arcs for $X = +1$ (solid blue) and $X = -1$ (dashed orange), with straight arrows marking final Bloch vectors; inactive spins remain at $\ket{0}$. (\textbf{a}) Unflagged spin ($b = 1/2$, $q = 1$, $I = 0.41618$~nats). (\textbf{b}) Flagged erasure ($b = \pi/4$, $q = 4/\pi^2$, $I = 0.28092$~nats). (\textbf{c}) No signal at exit ($b = \pi/2$, $q = 1/\pi^2$): both active trajectories meet at $\ket{1}$ and yield zero gain.}\label{fig:probes}
\end{figure}

Two mechanisms prevent the covariance in Eq.~\eqref{eq:cov} from fixing the gain. First, a hidden active flag shifts coupling into rare strong rotations at fixed variance while altering higher cumulants. Attach a classical flag active ($\ket{1}_{\rm flag}$) with probability $q$ independently of $X$ and hidden until exit:
\begin{equation}\label{eq:flag}
 G = \frac{b}{T}\ket{1}\!\bra{1}_{\rm flag}\otimes\tau_y,
 \qquad v = q(b/T)^2, \qquad a = w\sqrt{q}\,b.
\end{equation}
Reading the orthogonal flag first preserves all statistics and yields optimal gain $qD(w,\theta_b)$, where $\theta_b = \arccos|\cos 2b|$. At equal priors with $qb^2 = a^2$ ($0 < a \leq 1/2$), sweeping $b$ from $a$ to $\pi/2$ keeps the covariance in Eq.~\eqref{eq:triangle} identical while spanning all gains in $[0, J(2a)]$. For instance, $b = a$ produces weak noisy outcomes of gain $J(2a)$, $b = \pi/4$ yields perfect reads on active trials alongside erasures, and $b = \pi/2$ rotates both active branches to $\pm\ket{1}$ with zero net signal (Figure~\ref{fig:probes}). Announcing the flag before the pulse lowers the mean action to $qb$ under the stricter cutoff $b/2 \leq k$, whereas hiding it raises the action to $\sqrt{q}\,b$ at $\Kubo = \sqrt{q}\,b/2$.

Higher moments such as $qb^4$ separate the flagged protocols~\cite{Norris2016,Sung2019}. Second, even matching \emph{every} multitime moment of $G$ fails to fix the gain once mixed probes are allowed. Take $G = g\tau_y$ with $0 < a = gT \leq 1/2$, equal priors, and no purifying reference, and initialize each spin in $(1 + \xi\tau_z)/2$ ($0 \leq \xi \leq 1$). Because $G$ yields $\pm g$ with equal probability for every polarization $\xi$ and commutes with the evolution, all multitime moments of $G$ stay identical, much as in mixed-state metrology where quantum Fisher information can vanish despite positive generator variance~\cite{Braunstein1994,Toth2014}. The evolved states $\rho_\pm = \tfrac{1}{2}[1 + \xi(\cos 2a\,\tau_z \pm \sin 2a\,\tau_x)]$ have root fidelity $f = \norm{\sqrt{\rho_+}\sqrt{\rho_-}}_1$ obeying $f^2 = \operatorname{Tr}(\rho_+\rho_-) + 2\sqrt{\det\rho_+\det\rho_-} = 1 - \xi^2\sin^2(2a)$~\cite{Uhlmann1976,Jozsa1994,Miszczak2009}. Measuring $\tau_x$ attains the optimal symmetric-qubit gain~\cite{Varga2024} $I_\xi = \ln 2 - \Hb([1 - \xi\sin(2a)]/2) = \ln 2 - F(f)$ by Eq.~\eqref{eq:bh} applied to purifications with overlap $f$, spanning $[0, J(2a)]$ as $\xi$ runs from $0$ to $1$.

\Needspace{6\baselineskip}
\subsection{Comparison Between a Continuous Current and a Square Pulse}\label{sec:comparison}

\begin{figure}[!htbp]
\centering
\includegraphics[width=\linewidth]{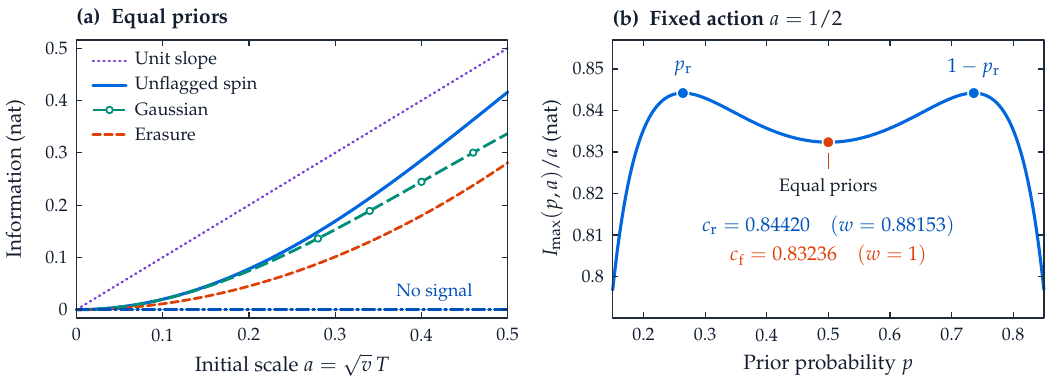}
\caption{Comparison of readout protocols. (\textbf{a}) Mutual information gain versus initial scale $a = \sqrt{v}\,T$ at equal priors; only unread discrete probes expend action $a$ directly. (\textbf{b}) Single-spin ratio $I_{\max}(p,a)/a$ at fixed $a = 1/2$ ($gT = 1/(2w)$), reaching $\creset = 0.84420$ at $p_{\rm r}$ and $1 - p_{\rm r}$ and $\cfair = 0.83236$ at $p = 1/2$.}\label{fig:reset}
\end{figure}

At equal priors, $\eta = 1$, $\kappa = vT$, and $a = \sqrt{v}\,T$, the Gaussian statistic $U = Y_T/\sqrt{T} = 2aX + Z$ ($Z \sim \mathcal{N}(0,1)$) has likelihood ratio $e^{4aU}$ and mutual information
\begin{equation}\label{eq:gaussfull}
 I_{\rm G}(a) = \ln 2 - \E_Z\ln\big[1 + e^{-4a(2a+Z)}\big].
\end{equation}
At $a = 1/2$, this gives $I_{\rm G} \simeq 0.33683$ nats, falling below the unflagged spin ($0.41618$ nats) and below the linear extrapolation $2a^2 = 0.5$ nats by Duncan's deficit $2\kappa\int_0^T\E[m_u^2]\,\dd u \simeq 0.16317$~\cite{Duncan1970,Guo2005}, because early increments already reduce the uncertainty. Assigning the \emph{effective} prior-weighted frequency $w(p_u)\sqrt{v}$ (rather than the diverging microscopic action analyzed in Section~\ref{sec:limit}) and identifying $\E w(p_u) = e^{-2\kappa u}$ via the overlap of $\mathcal{N}(\pm 2\sqrt{\kappa}\,u, u)$ in Eq.~\eqref{eq:bh} gives
\begin{equation}\label{eq:gaussaction}
 A_{\rm G} = \sqrt{v}\int_0^T e^{-2\kappa u}\,\dd u = \frac{1 - e^{-2a^2}}{2a}.
\end{equation}
At $a = 1/2$, $A_{\rm G} \simeq 0.39347$ gives $I_{\rm G}/A_{\rm G} \simeq 0.85605 > \creset$. Ongoing posterior updates lower the total gain relative to the spin yet trim the effective prior-weighted cost enough to beat $\creset$ (Figure~\ref{fig:reset}).

\section{Adaptive Feedback and Quantum Memory}\label{sec:adaptive}

\subsection{Pre-Existing Apparatus Information and the General Action Bound}\label{sec:window}

A spin paused at the equator yields a full bit upon later measurement while $\Omega = 0$. Bounding the information extracted over $[s,t]$ therefore requires accounting for signal already stored in the apparatus at time $s$. Removing the half-unit pulse cap, we now let the receiver retain probes in quantum memory for joint measurements. Adaptive local measurements match joint-measurement minimum error for pure-state copies~\cite{Acin2005} but can fall short for mixed states~\cite{Higgins2011}, and here past outcomes may also steer subsequent couplings. We consider protocols with any finite number $N$ of readings, each scheduled prior to its outcome using past records and independent randomness, with finite action integrals and idle padding ($G = 0$) after stopping.

For conditional apparatus states $\rho_\pm$ at time $s$, define the Uhlmann fidelity angle and stored action by
\begin{equation}\label{eq:angle}
 \theta_s = \arccos\norm{\sqrt{\rho_+}\sqrt{\rho_-}}_1,
 \qquad \Ain(s) = \tfrac{1}{2}\E[w(p_s)\theta_s],
\end{equation}
which matches the spent action along the first arc of Eq.~\eqref{eq:units} and vanishes whenever $\rho_+ = \rho_-$ or $w(p_s) = 0$. Because $\Ain(s)$ is a prior-weighted fidelity angle expressed in action units, scaling it by $\cbin$ yields an upper bound on extractable nats. For orthogonal equal-prior pure states, $\Ain = \pi/4 \simeq 0.78540$ gives $\cbin\Ain \simeq 0.73031$ nats, sitting cleanly above the accessible information $\ln 2 \simeq 0.69315$ nats.

\Needspace{6\baselineskip}
\begin{Theorem}[Quantum memory]\label{thm:memory}
For any finite adaptive protocol with quantum memory and any interval $s < t$,
\begin{equation}\label{eq:memory}
 I_{s,t} \leq \cbin\big[A_{s,t} + \Ain(s)\big],
 \qquad \cbin = \max_{0 < \theta \leq \pi/2} \frac{2J(\theta)}{\theta}
        = 0.9298614934\ldots.
\end{equation}
Both coefficients are sharp.
\end{Theorem}

Starting from a common state ($\Ain(0) = 0$), neither adaptive feedback nor quantum memory can surpass the efficiency ratio of a single spin. The jump from $\creset$ to $\cbin$ arises entirely from lifting the half-unit pulse cap (Table~\ref{tab:regimes}). Driving the spin all the way to orthogonality yields only $4\ln 2/\pi \simeq 0.88254$ nats per unit action, because the marginal return $J'(\theta) = \cos\theta\,\ath(\sin\theta)$ vanishes as $\theta \to \pi/2$. Stopping slightly early at $\phist \simeq 1.36421$ ($a_* = \phist/2 \simeq 0.68210$, error $\simeq 1.06\%$) yields $J(\phist) \simeq 0.63426$ nats and attains $\cbin$.

\begin{table}[!htbp]
\caption{Maximum gain per unit mean action from a common start. One spin attains each bound with $w = 2\sqrt{p(1-p)}$, $\theta = 2gT$, and $a = wgT$ (valid for $p$ or $1-p$).}\label{tab:regimes}
\tableformat
\begin{tabular*}{\linewidth}{@{\extracolsep{\fill}}lcccc@{}}
\toprule
\textbf{Protocol constraint} & \textbf{$p$} & \textbf{$w$} & \textbf{Area $gT$} & \textbf{Max ratio (nat/action)}\\
\midrule
Half unit, every prior & 0.50000 & 1.00000 & 0.50000 & 0.83236\\
Half unit, current prior & 0.26394 & 0.88153 & 0.56719 & 0.84420\\
No pulse limit & 0.50000 & 1.00000 & 0.68210 & 0.92986\\
\bottomrule
\end{tabular*}
\end{table}

\Needspace{7\baselineskip}
\subsection{Joint Record--Apparatus Angle and Proof of Theorem~\ref{thm:memory}}\label{sec:proof}

The proof tracks total distinguishability across record $r$ and apparatus via one angle $\phi_r$. Coherent evolution grows $\phi_r$ at a weighted rate at most $2\Omega$, while readings move distinguishability to the record without raising the $Q$-average of $\phi_r$ ($Q = (P_+ + P_-)/2$). Bayes' rule converts this to mean action, leaving a classical inequality for unequal priors (Appendix~\ref{app:prior}).

\begin{proof}[Proof of Theorem~\ref{thm:memory}]
Fix a history at $s$ with $p = p_s \in (0,1)$, and purify $\rho_\pm$ with an inaccessible auxiliary system so that $|\ov{\psi_+}{\psi_-}| = \cos\theta_s$~\cite{Uhlmann1976}. Let $\vartheta_r$ be the ray angle between the propagated pure states after partial record $r$. Describe each measurement outcome $y$ by an instrument~\cite{Davies1970} with Kraus operator $K_y$ ($\sum_y K_y^\dagger K_y = 1$)~\cite{Kraus1971}, folding multiple operators per outcome into an unmeasured index space ($K_y = \sum_j \ket{j}\otimes K_{yj}$) and replacing sums by integrals for continuous outcomes~\cite{Ozawa1984}.

With branch likelihoods $P_\pm(r)$, actual law $P = pP_+ + (1-p)P_-$, and auxiliary mixture $Q = (P_+ + P_-)/2$, the posteriors $p_r = pP_+(r)/P(r)$ and $q_r = P_+(r)/(2Q(r))$ satisfy
\begin{equation}\label{eq:weights}
 P(r)w(p_r) = w(p)\sqrt{P_+(r)P_-(r)} = w(p)Q(r)w(q_r).
\end{equation}
Define the joint angle
\begin{equation}\label{eq:phi}
 \phi_r = \arccos\!\big[w(q_r)\cos\vartheta_r\big] \in [0,\pi/2],
\end{equation}
which equals $\theta_s$ at time $s$, reduces to $\arcsin|2q_r-1|$ when $\vartheta_r = 0$, and saturates at $\pi/2$ once a label is ruled out. Between readings, $q_r$ stays fixed and $\phi_r \geq \vartheta_r$ implies $w(q_r)\sin\vartheta_r/\sin\phi_r \leq w(q_r)$ (with $\phi_r = \vartheta_r$ whenever $\phi_r = 0$). Equations~\eqref{eq:speed} and~\eqref{eq:weights} then give, almost everywhere,
\begin{equation}\label{eq:growth}
 w(p)Q(r)|\dot{\phi}_r| \leq P(r)w(p_r)|\dot{\vartheta}_r| \leq 2P(r)\Omega,
\end{equation}
vanishing on the left once a label has been eliminated.

At a reading conditioned on partial record $r$, let $p_\pm = P_\pm(y\given r)$ and $D_y = Q(y\given r) = q_r p_+ + (1 - q_r)p_-$. Whenever $D_y > 0$, Bayes' rule gives $q_{\rm after} = q_r p_+/D_y$ and $w(q_{\rm after}) = w(q_r)\sqrt{p_+ p_-}/D_y$. In the conditional $Q$-expectation, $D_y$ cancels the denominator while $\sqrt{p_+ p_-}$ cancels the normalization factors of the updated states $K_y\ket{\psi_\pm}/\sqrt{p_\pm}$; outcomes supported on a single branch contribute zero to both sides. By the triangle inequality and completeness of $\{K_y\}$,
\begin{equation}\label{eq:read}
 \Ezero[\cos\phi_{\rm after}\given r]
 = w(q_r)\sum_y \big|\bra{\psi_+}K_y^\dagger K_y\ket{\psi_-}\big|
 \geq w(q_r)|\ov{\psi_+}{\psi_-}| = \cos\phi_r,
\end{equation}
so concavity and monotonicity of $\arccos$ imply $\Ezero[\phi_{\rm after}\given r] \leq \phi_r$.

For the final record at time $t$, set $z = (P_+ - P_-)/(P_+ + P_-) = 2q_t - 1$, noting that $\arcsin|z| \leq \phi_t$. Integrating Eq.~\eqref{eq:growth} between consecutive readings (each scheduled before its outcome), applying the tower property over the finite round sum (including idle padding), and converting $Q$ to $P$ gives
\begin{equation}\label{eq:sum}
 w(p)\Ezero\arcsin|z| \leq w(p)\theta_s + 2\int_s^t \E_P\Omega(u)\,\dd u.
\end{equation}
At equal priors, $I_p(X;r) = \Ezero J(\arcsin|z|) \leq \tfrac{1}{2}\cbin\Ezero\arcsin|z|$ follows directly from the definition of $\cbin$. For general priors, Appendix~\ref{app:prior} establishes
\begin{equation}\label{eq:prior}
 I_p(X;r) \leq \tfrac{1}{2}\cbin w(p)\Ezero\arcsin|z|.
\end{equation}
Combining Eqs.~\eqref{eq:sum} and~\eqref{eq:prior} and averaging over initial histories yields Eq.~\eqref{eq:memory}. A single spin at equal priors rotated to $\phist$ and measured along $\tau_x$ attains both coefficients: from $t = 0$ with $\Ain(0) = 0$ and $A_{0,t} = \phist/2$, or starting right after the pulse with $\Ain(s) = \phist/2$ and zero further action.
\end{proof}

\Needspace{7\baselineskip}
\subsection{Optimal Gain--Action Frontier at Fixed Mean Action}\label{sec:frontier}

Constraining only the mean action $A_{0,t} \leq a$ from a common start at equal priors allows individual runs to fire pulses stronger than $a$, lifting the low-action gain onto the linear tangent
\begin{equation}\label{eq:frontier}
 I_{\rm mean}(a) =
 \begin{cases}
  \cbin a, & 0 \leq a \leq a_*,\\
  J(2a), & a_* < a < \pi/4,\\
  \ln 2, & a \geq \pi/4,
 \end{cases}
\end{equation}
with $a_* = \phist/2 \simeq 0.68210$. Defining the concave envelope $\widehat{J}(\theta)$ to follow the tangent $(\cbin/2)\theta$ on $[0,\phist]$, $J(\theta)$ on $(\phist,\pi/2]$ (where $J'' < 0$ by Appendix~\ref{app:constants}), and $\ln 2$ beyond, Jensen's inequality and Eq.~\eqref{eq:sum} give
\begin{equation}\label{eq:envelope}
 I_{0,t} = \Ezero J(\arcsin|z|)
 \leq \widehat{J}\big(\Ezero\arcsin|z|\big)
 \leq \widehat{J}\big(\min\{2a, \pi/2\}\big).
\end{equation}
For $a \geq a_*$, a single pulse of action $\min(a,\pi/4)$ attains the bound. For $a < a_*$, announcing an independent coin flip of probability $a/a_*$ and applying $\phist$ only on heads achieves $\cbin a$. At $a = a_*/2$, this time-sharing yields $0.31713$ nats compared with $0.21457$ nats from halving every pulse, though each active pulse exceeds the sampling cutoff ($\Kubo = a_*/2 \simeq 0.34105 > 1/4$).

\subsection{Root-Mean-Square and Peak-Coupling Constraints}\label{sec:rms}

Rare strong pulses disappear once we constrain the quadratic fluctuation budget. Define the integrated RMS frequency
\begin{equation}\label{eq:rms}
 A_2 = \int_0^T \sqrt{\E_P[\Omega(u)^2]}\,\dd u \geq A_{0,T},
\end{equation}
or impose a pointwise peak bound $g_{\max}$ on half the spectral range of $G(u)$, since only $H_+ - H_- = 2\hbar G$ drives branch separation~\cite{Acin2001,Aharonov2002}.

\Needspace{6\baselineskip}
\begin{Theorem}[RMS and peak constraints]\label{thm:rms}
Fix $0 < p < 1$ and a common initial state. Over $[0,T]$ under $A_2 \leq a$ or a peak bound $g_{\max}$, the largest gains for finite adaptive protocols with quantum memory are, respectively,
\begin{equation}\label{eq:peak}
\begin{aligned}
 I_{\rm rms}(p,a) &= D\big(w, \min\{2a/w, \pi/2\}\big),\\
 I_{\rm peak}(p,T) &= D\big(w, \min\{2g_{\max}T, \pi/2\}\big).
\end{aligned}
\end{equation}
\end{Theorem}

\begin{proof}
Define an ensemble angle $\Theta$ via $L = \cos\Theta = \Ezero\cos\phi_r = \E_P[w(p_r)\cos\vartheta_r]/w(p)$ using Eq.~\eqref{eq:weights}. By Eq.~\eqref{eq:read}, readings cannot decrease $L$. Because $\E_P[w(p_r)^2] \leq w(p)^2$ by the law of total variance, Cauchy--Schwarz gives
\begin{equation}\label{eq:cauchy}
 L^2 \leq \E_P[\cos^2\vartheta_r], \qquad \E_P[\sin^2\vartheta_r] \leq \sin^2\Theta,
\end{equation}
and Eq.~\eqref{eq:speed} bounds the interaction derivative by
\begin{equation}\label{eq:speed2}
 w(p)|\dot{L}_{\rm int}| \leq 2\E_P[\Omega\sin\vartheta_r]
 \leq 2\sqrt{\E_P[\Omega^2]}\,\sin\Theta.
\end{equation}
Under $g_{\max}$, we have $|\dot{\vartheta}_r| \leq 2g_{\max}$, while $w(q_r)\sin\vartheta_r \leq \sin\phi_r$ and concavity yield $|\dot{L}_{\rm int}| \leq 2g_{\max}\sin\Theta$.

For history-dependent reading times $T_j$ chosen before their outcomes, Fubini's theorem gives the bounded-variation decomposition
\begin{equation}\label{eq:jump}
 L(t) = 1 + \int_0^t \dot{L}_{\rm int}(u)\,\dd u
 + \sum_{j=1}^N \Ezero\!\big[\mathbf{1}_{\{T_j \leq t\}}\Delta_j\cos\phi\big],
\end{equation}
whose jump sum is nondecreasing by Eq.~\eqref{eq:read}. Apply the chain rule to $\arccos[(1-\epsilon)L]$ for $0 < \epsilon < 1$. Nondecreasing measurement increments can only lower this angle, while the interaction coefficient satisfies $(1-\epsilon)\sin\Theta / \sqrt{1-(1-\epsilon)^2 L^2} \leq 1$. Letting $\epsilon \downarrow 0$ yields $\Theta(T) \leq \min\{2A_2/w, \pi/2\}$ or $\min\{2g_{\max}T, \pi/2\}$. Since $\E_P w(p_T) \geq w\cos\Theta(T)$, convexity of $F$ gives $I_{0,T} \leq D(w,\Theta(T))$, attained by a single spin.
\end{proof}

\Needspace{8\baselineskip}
\subsection{Delayed Readout and Stored-Signal Diagnostics}\label{sec:delay}

\begin{figure}[!htbp]
\centering
\includegraphics[width=\linewidth]{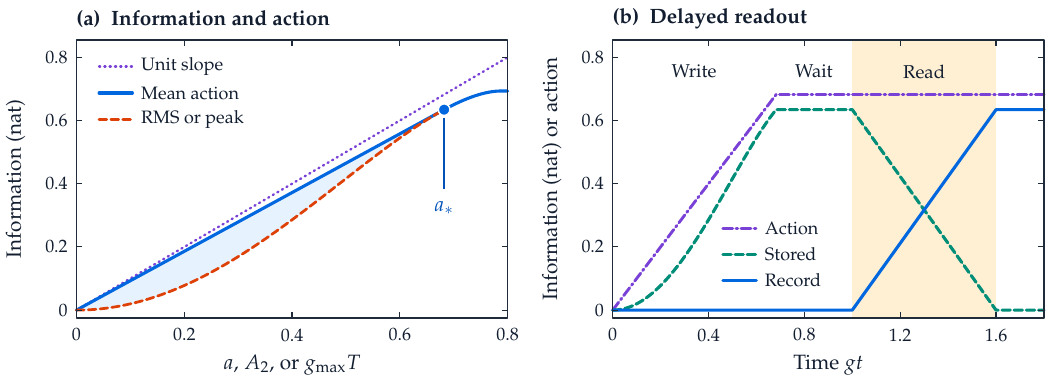}
\caption{Information gain and stored action at equal priors. (\textbf{a}) Optimal gain under mean action $a$, RMS action $A_2$, or peak coupling $g_{\max}T$, coinciding above $a_* \simeq 0.68210$. (\textbf{b}) Delayed readout uniform on $1 \leq gt \leq 1.6$ after a write pulse ending at $gt = a_*$: recorded gain (blue, nats) rises at $gJ(\phist)/0.6$ as stored information $(1-f)J(\phist)$ (green, nats) falls symmetrically, while accumulated action $a_*$ (purple, equal to $J(\phist)/\cbin$) stays fixed across the wait and read stages.}\label{fig:time}
\end{figure}

Figure~\textcolor{linkblue}{\ref{fig:time}(a)} compares all three budgets at equal priors. Below $a_*$, both the RMS and peak bounds suppress time-sharing and collapse back onto the single-spin curve $J(2a)$, while the mean-action envelope rises linearly above them; above $a_*$, all three curves merge. Panel~(b) separates writing from reading: a spin is rotated to $\phist$ during the write stage ($0 \leq gt \leq a_*$), held isolated with $\Omega = 0$, and read at a random time uniform on $1 \leq gt \leq 1.6$ independently of $X$. Once a fraction $f$ of trials has been measured, the record holds $fJ(\phist)$ nats and $(1 - f)J(\phist)$ nats remain stored in the apparatus. In general, observing $I_{s,t} > \cbin A_{s,t}$ diagnoses pre-existing stored signal via Theorem~\ref{thm:memory}:
\begin{equation}\label{eq:diagnostic}
 \Ain(s) \geq \max\!\big\{0,\ I_{s,t}/\cbin - A_{s,t}\big\}.
\end{equation}

\section{Continuous-Time Limits, Gaussian Output Cost, and Error-Rate Benchmarks}\label{sec:continuous}

\subsection{Finite-Protocol Approximations and Local Rate Bounds}\label{sec:local}

Fix a history $R_s = r$, write $I_\delta$ for the information gained over $[s, s+\delta]$, and assume $\Omega = \Omega(s,r) < \infty$. If each admissible readout admits finite approximating protocols satisfying
\begin{equation}\label{eq:matching}
 I^{\rm fin}_\delta = I_\delta + o(\delta), \qquad
 A^{\rm fin}_\delta = \Omega(s,r)\delta + o(\delta), \qquad
 \Ain^{\rm fin} = o(\delta),
\end{equation}
then dividing Theorem~\ref{thm:memory} by $\delta$, taking the upper limit, and optimizing over readouts yields
\begin{equation}\label{eq:local}
 \Cp(s,r) \leq \cbin\Omega(s,r).
\end{equation}
For complete reset rounds obeying the caps of Theorem~\ref{thm:reset}, replace $\cbin$ by $\creset$ or $\cfair$ accordingly; these local bounds require no separate sampling cutoff.

Justifying Eq.~\eqref{eq:matching} requires properties of the device dynamics. At equal priors with $\Omega > 0$, artificial $\delta$-dependent simulators match $(I_\delta, \Omega\delta)$ whenever $\limsup_{\delta\downarrow 0} I_\delta/\delta \leq \cbin\Omega$: set $a_0 = \Omega\delta$, apply the optimal spin pulse with announced probability $a_0/a_*$, and measure optimally with probability $\min\{1, I_\delta/(\cbin a_0)\}$ (trivially otherwise). Starting fresh gives action $a_0$ and gain $\min\{I_\delta, \cbin a_0\}$, within $o(\delta)$ of $I_\delta$. Scalar matching over one window $\delta$ cannot replace a fixed continuous-time device.

A dynamical alternative uses the overlap between conditional output states. Suppose every admissible readout embeds into a common measurement on two pure states (possibly purifications that include the record) with absolute overlap $b_\delta$. For $0 < p < 1$, the Cauchy--Schwarz step in Eq.~\eqref{eq:bh} and convexity of $F$ give
\[
 I_\delta \leq F(w) - F(wb_\delta) \leq wF'(w)(1 - b_\delta).
\]
If a fixed device satisfies $\limsup_{\delta\downarrow 0}(1 - b_\delta)/\delta \leq L$ uniformly over readouts, then $\Cp \leq wF'(w)L$, giving the unit ceiling when $wF'(w)L \leq \Omega$. Initially identical unit vectors separating linearly in norm yield $1 - b_\delta = O(\delta^2)$ and zero rate, so a nonzero rate demands linear overlap decay from the dynamics.

\begin{figure}[!htbp]
\centering
\includegraphics[width=\linewidth]{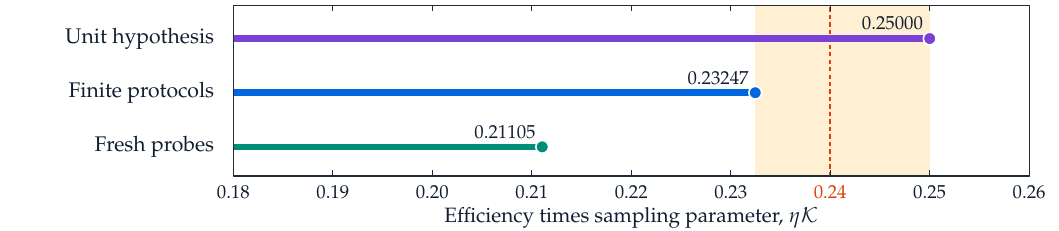}
\caption{Thresholds for $\eta\Kubo$ in the Gaussian model: unit ceiling ($1/4$), finite-protocol matching ($\cbin/4$), and capped current-prior resets ($\creset/4$). In the shaded band, the Gaussian rate exceeds Eq.~\eqref{eq:local} under the unit ceiling; the dashed line marks $0.24$. Realizing a rate there requires a fixed device reproducing the output law.}\label{fig:band}
\end{figure}

\Needspace{6\baselineskip}
Writing $I = I_\delta$, $I_f = I_\delta^{\rm fin}$, $A_f = A_\delta^{\rm fin}$, and $a_0 = \Omega\delta$, Theorem~\ref{thm:memory} gives
\begin{equation}\label{eq:localgap}
 [I - \cbin a_0]_+ \leq |I - I_f| + \cbin\big(|A_f - a_0| + \Ain^{\rm fin}\big).
\end{equation}
For the Gaussian rate in Eq.~\eqref{eq:kubo} with $\Omega > 0$, finite-protocol matching requires $\eta\Kubo \leq \cbin/4 \simeq 0.23247$ ($\creset/4 \simeq 0.21105$ for capped current-prior resets). At $\eta = 1$ and $\Kubo = 0.24$, the rate $0.96\Omega$ satisfies the unit ceiling, yet the right-hand side of Eq.~\eqref{eq:localgap} divided by $a_0$ stays at least $0.96 - \cbin \simeq 0.03014$ in the limit. This excludes the approximation in Eq.~\eqref{eq:matching} for that rate and leaves the narrow band $\cbin/4 < \eta\Kubo \leq 1/4$ open under Hypothesis~\ref{hyp:np} (Figure~\ref{fig:band}).

\subsection{Short-Time Scaling Regimes}\label{sec:limit}

Short-time readout splits into three distinct regimes as $\delta \downarrow 0$. When the coupling remains bounded and fixed, expanding Theorem~\ref{thm:rms} gives
\begin{equation}\label{eq:quadratic}
 I_{\rm rms}(p,a) = \frac{2F'(w)}{w}\,a^2 + O(a^4),
\end{equation}
so $A_2 = o(\sqrt{\delta})$ forces zero initial rate. For any fixed common-start protocol covered by Theorem~\ref{thm:rms}, local integrability of $\E_P[\Omega^2]$ suffices because $A_2^2 \leq \delta\int_0^\delta\E_P[\Omega^2]\,\dd u$.

Under diffusive scaling $g = \alpha/\sqrt{\delta}$~\cite{Attal2006}, measuring $\tau_x$ on a fresh spin every $\delta$ seconds~\cite{Gross2018} yields (with $j(x) = \ln 2 - \Hb((1+x)/2)$)
\begin{equation}\label{eq:weak}
 I_{\rm step} = j(\sin 2g\delta) - j(m\sin 2g\delta) = 2w^2 g^2 \delta^2 + O((g\delta)^4).
\end{equation}
As $\delta \downarrow 0$, suitable readouts converge to diffusion currents~\cite{Pellegrini2008,Bauer2013} of rate $2w^2\alpha^2$ ($\kappa = \alpha^2$, $v = \kappa/\delta$). Here $\Omega = w\alpha/\sqrt{\delta}$ diverges, the accumulated action scales as $O(\sqrt{\delta})$, and Eq.~\eqref{eq:matching} breaks down at finite $\Omega$.

Rare strong pulses instead yield linear mean action. At equal priors, an announced coin flip of probability $\nu\delta$ fires $g = a_*/\delta$ followed by a $\tau_x$ measurement (doing nothing otherwise), giving
\begin{equation}\label{eq:rare}
 A_{0,\delta} = \nu\delta a_*, \qquad A_2 = \sqrt{\nu\delta}\,a_*,
 \qquad I_{0,\delta} = \nu\delta J(\phist) = \cbin A_{0,\delta}.
\end{equation}
Setting $\nu = \Omega/a_*$ and randomly substituting a one-outcome measurement before readout reproduces any rate in $[0, \cbin\Omega]$. Both diffusive scaling and rare-pulse triggering adjust $g$ with $\delta$, so each describes a $\delta$-dependent family of devices.

\subsection{Action Cost of Reproducing a Gaussian Increment}\label{sec:gaussianlaw}

At equal priors, choosing $\nu = 2\eta\kappa/J(\phist)$ in Eq.~\eqref{eq:rare} matches the Gaussian information rate with mean action $2\eta\kappa\delta/\cbin = O(\delta)$ by concentrating all evidence into rare, decisive outcomes. A true Gaussian current, by contrast, delivers weak evidence on almost every run, and reproducing both conditional increment laws costs $\Theta(\sqrt{\delta})$ mean action.

\Needspace{7\baselineskip}
\begin{Theorem}[Gaussian output law]\label{thm:law}
Fix $0 < p < 1$, $\eta\kappa > 0$, and a common start. Over all finite adaptive protocols with unrestricted pulse strength, the minimum mean action reproducing both conditional laws of $U = (Y_{s+\delta} - Y_s)/\sqrt{\delta} = \mu X + Z$ ($Z \sim \mathcal{N}(0,1)$, $\mu = 2\sqrt{\eta\kappa\delta}$) is
\begin{equation}\label{eq:law}
 A_{\rm law} = \frac{w}{2}\,\Ezero\arcsin|\tanh(\mu U)|
 = w\sqrt{2\eta\kappa\delta/\pi} + O(\delta^{3/2}),
\end{equation}
where $Q$ is the equal mixture of the two conditional laws of $U$.
\end{Theorem}

\begin{proof}
The likelihood contrast of $U$ is $z = \tanh(\mu U)$. Extracting $U$ from a larger record conditionally averages this contrast under $Q$, so convexity of $\arcsin|\cdot|$ and Eq.~\eqref{eq:sum} ($\theta_s = 0$) establish the lower bound. To attain it, write $U = \sigma\zeta$ with magnitude $\zeta = |U|$ and sign $\sigma \in \{\pm 1\}$. Because $\zeta$ shares the same distribution for $X = \pm 1$, it can be sampled locally as $|\mu + Z|$ at zero interaction cost. Matching the density ratio $e^{2\mu X\zeta}$ then requires $\E[\sigma\given X,\zeta] = X\tanh(\mu\zeta)$, achieved by rotating one spin by $b = \tfrac{1}{2}\arcsin(\tanh(\mu\zeta))$ and measuring $\tau_x$ at cost $wb$. Expanding $\arcsin(\tanh v) = v + O(v^3)$ with $\E\zeta = \sqrt{2/\pi} + O(\mu^2)$ and bounded $\E\zeta^3$ gives Eq.~\eqref{eq:law}.
\end{proof}

This $\sqrt{\delta}$ barrier persists under approximation. The branch total variation distance is $\Ezero|z| = 2\Phi(\mu) - 1$ ($\Phi$ the standard normal CDF). Reproducing both branches within $o(\sqrt{\delta})$ in total variation still forces $A_{s,s+\delta} + \Ain(s) \geq w\sqrt{2\eta\kappa\delta/\pi} - o(\sqrt{\delta})$ via the triangle inequality, $\arcsin|z| \geq |z|$, and Eq.~\eqref{eq:sum}. Matching the joint label--output law within total variation error $e$ with $\Hb(e) + e\ln 2 = o(\delta)$ suffices for first-order gain matching, yet at fixed $0 < p < 1$ forces both branch errors to be $o(\delta)$, incompatible with $O(\delta)$ action.

\subsection{Experimental Error-Rate Bounds and Calibration}\label{sec:test}

To set the scale, Yoneda et al.~\cite{Yoneda2020} used a $0.53~\mu\mathrm{s}$ controlled-phase pulse in silicon; here $4gT = \pi$ gives $g \simeq 1.48~\mu\mathrm{s}^{-1}$, so half a unit of action at equal priors takes $0.34~\mu\mathrm{s}$. Tests should stay short compared with source relaxation, monitor jumps~\cite{Gambetta2007,Vijay2011}, residual cavity fields~\cite{McClure2016}, crosstalk, and drift, and calibrate pulse areas, active fractions, and Eq.~\eqref{eq:cov} independently of the gain.

For reset trials, calibrate conditional outcome laws on known labels and track each prior $p_j$ from preceding outcomes. Accumulating $w(p_j)g_jT_j$ over applied pulses yields mean action, while $g_jT_j \leq 1/2$ (every-prior) or $w(p_j)g_jT_j \leq 1/2$ (current-prior) checks the cap. Evaluate decision errors on independent trials and propagate pulse-area and posterior uncertainties.

Hard decisions discard soft confidence~\cite{DAnjou2014,Xue2020}, yet a decision error probability $\epsilon < 1/2$ from equal priors and an uncorrelated start still tests the bounds. Given $R_t$ and a fixed decision rule, the error indicator fixes $X$, so binary Fano's inequality~\cite{Feder1994} gives
\begin{equation}\label{eq:witness}
 H(X\given R_t) = H(\mathbf{1}_{\rm error}\given R_t) \leq \Hb(\epsilon).
\end{equation}
If a memoryless port remains in $\Kubo \leq 1/4$ with an absolutely continuous mean gain whose derivative equals the mean conditional rate almost everywhere, integrating Eq.~\eqref{eq:np} yields
\begin{equation}\label{eq:decision}
 \ln 2 - \Hb(\epsilon) \leq I_{0,t} \leq A_{0,t},
\end{equation}
whereas discrete scheduled readings introduce jumps missed by rate integration. For finite binary protocols, maximum-likelihood accuracy $(1 + |z|)/2$ implies $1 - 2\epsilon \leq \Ezero|z|$, and convexity of $\arcsin$ combined with Eq.~\eqref{eq:sum} yields the sharper limit
\begin{equation}\label{eq:minaction}
 A_{0,t} \geq \tfrac{1}{2}\arcsin(1 - 2\epsilon),
\end{equation}
attained by a single spin of area $\tfrac{1}{2}\arcsin(1 - 2\epsilon)$ measured along $\tau_x$. Table~\ref{tab:costs} compares these bounds with the optimal reset costs proved next.

\begin{table}[!htbp]
\caption{Mean action at $5\%$ error for a fair bit. The information bound equals $[\ln 2 - \Hb(0.05)]$ divided by the corresponding efficiency limit.}\label{tab:costs}
\tableformat
\begin{tabular*}{\linewidth}{@{\extracolsep{\fill}}lcc@{}}
\toprule
\textbf{Readout regime} & \textbf{Information bound} & \textbf{Exact minimum}\\
\midrule
Integrated rate hypothesis (Eq.~\eqref{eq:decision}) & 0.49463 & ---\\
Unrestricted finite protocol & 0.53194 & 0.55988\\
Reset rounds, current-prior rule & 0.58592 & 0.60351\\
Reset rounds, every-prior rule & 0.59426 & 0.61357\\
\bottomrule
\end{tabular*}
\end{table}

\Needspace{6\baselineskip}
\subsection{Optimal Sequential Readout with Fresh Probes}\label{sec:example}

A reset round can report a candidate bit and its reliability, retaining sign information instead of an inconclusive outcome~\cite{Bagan2012}. Unlike copy-minimizing sequential discrimination~\cite{Martinez2021,Tian2024}, the updated posterior also sets the next pulse's action cost. Here and in Appendix~\ref{app:stop}, $x$, $y$, and $z$ denote uncertainty levels $w(p)$, distinct from the likelihood contrast in Section~\ref{sec:proof}.

\begin{Theorem}[Optimal reset strategies]\label{thm:decision}
For a fair bit, consider finite adaptive reset protocols as in Theorem~\ref{thm:reset} with mean error at most $\epsilon \in [0, 1/2]$. Write $h = w(p)$, $d(h) = \sqrt{1 - h^2}$, $t_\epsilon = 2\sqrt{\epsilon(1 - \epsilon)}$, $c_0 = \cos 1$, and $\epsilon_1 = (1 - \sin 1)/2 \simeq 0.0792645$. Under each half-unit cap, the minimum mean action $A$ and minimum worst-case round count $N$ are attained simultaneously whenever feasible.

For $\epsilon_1 \leq \epsilon < 1/2$, both rules give $A = \tfrac{1}{2}\arccos t_\epsilon$ and $N = 1$, while at $\epsilon = 1/2$ both minima vanish. For $0 < \epsilon < \epsilon_1$, the minima split between the two rules.

\emph{(i) Every-prior calibration.} If each selected pulse must meet the half-unit cap at every prior, then
\begin{equation}\label{eq:resetfrontier}
 A_{\mathrm f} = \frac{1 - t_\epsilon}{2(1 - c_0)}, \qquad
 N_{\mathrm f} = \left\lceil\frac{\ln t_\epsilon}{\ln c_0}\right\rceil.
\end{equation}
The optimal construction achieves conditional error $\epsilon$ on every terminal record, and zero error is infeasible in finitely many rounds.

\emph{(ii) Current-prior calibration.} If each pulse need only meet the half-unit cap at its actual prior, then $A_{\mathrm r} = (1 + q)/2 < A_{\mathrm f}$ and $N_{\mathrm r} = 2$. Let $f(v) = v\cos(1/v)$ on $[2/\pi, 1]$ and define
\begin{equation}\label{eq:currentsolve}
 z = f(y), \qquad s = \frac{zf'(y)}{d(z)}, \qquad x = \frac{s}{\sqrt{1 + s^2}}, \qquad q = \frac{c_0 - x}{y - x}.
\end{equation}
There is a unique $2/\pi < y < 1$ with $0 < x < c_0$ satisfying
\begin{equation}\label{eq:two}
 (1 - q)d(x) + q\,d(z) = 1 - 2\epsilon.
\end{equation}
At $\epsilon = 0$, the minima are $A_{\mathrm r} = \tfrac{1}{2} + \pi c_0/4 \simeq 0.92435$ and $N_{\mathrm r} = 2$.
\end{Theorem}

\begin{proof}
Equation~\eqref{eq:minaction} gives $A_{0,t} \geq \tfrac{1}{2}\arccos t_\epsilon$. A single spin at $\theta = \arccos t_\epsilon$ attains this bound in one round for $\epsilon \geq \epsilon_1$, with blind guessing at $\epsilon = 1/2$. Below $\epsilon_1$ the required action exceeds $1/2$, so at least two rounds are needed. The conditional Bayes error is $(1 - d(h))/2$; by concavity, $d(\E h_{\rm end}) \geq \E d(h_{\rm end}) \geq 1 - 2\epsilon$, and hence $\E h_{\rm end} \leq t_\epsilon$.

Given record $R$, Eqs.~\eqref{eq:speed} and~\eqref{eq:bh} yield $h\theta \leq 2a \leq 1$ and $\E[h'\given R] \geq h\cos\theta$ for the next uncertainty $h'$. Under Rule~(i), testing the same input and pulse at $p = 1/2$ forces $\theta \leq 1$. Padding early stops with idle rounds gives $c_0^N \leq \E h_{\rm end} \leq t_\epsilon$, which proves the round bound and excludes zero error. Convexity on $[0,1]$ implies
\begin{equation}\label{eq:uniformfloor}
 h - \E[h'\given R] \leq h(1 - \cos\theta) \leq (1 - c_0)h\theta \leq 2(1 - c_0)a.
\end{equation}
Taking expectations and summing over rounds establishes the action lower bound in Eq.~\eqref{eq:resetfrontier}.

\emph{First measurement.} For $0 < \epsilon < \epsilon_1$, apply a spin pulse with $\theta_1 = 1$. Given $0 < x < c_0 \leq y \leq 1$ and $q = (c_0 - x)/(y - x)$, report an uncertainty $h \in \{x, y\}$ and a sign $\sigma = \pm 1$ with probabilities
\begin{equation}\label{eq:povm}
 P(h,\sigma\given X) = \tfrac{\lambda_h}{2}[1 + \sigma X d(h)],
 \qquad \lambda_x = 1 - q, \qquad \lambda_y = q.
\end{equation}
The unit vectors of square-root probabilities have inner product $(1 - q)x + qy = c_0$, matching the spinor overlap. Equal Gram matrices guarantee an isometry to these vectors, followed by a projective basis measurement. Each outcome of positive probability updates the posterior mean to $\sigma d(h)$ and the uncertainty to $h$.

\emph{Rule~(i).} Set $y = t_\epsilon/c_0^{N_{\mathrm f}-1} \in [c_0, 1)$ and $x = c_0 y$. Perform $N_{\mathrm f} - 2$ further rounds after outcome $x$ and $N_{\mathrm f} - 1$ after outcome $y$, each using $\theta = 1$ and the updated Helstrom axis in Eq.~\eqref{eq:axis}, which multiplies $h$ by $c_0$ regardless of sign. Both paths terminate at uncertainty $t_\epsilon$ (with the longer path occurring with positive probability), and every active round costs $h/2$ and saturates Eq.~\eqref{eq:uniformfloor}.

\emph{Rule~(ii).} Use the solution of Eqs.~\eqref{eq:currentsolve}--\eqref{eq:two}. Stop upon observing $x$ and report the sign. Upon observing $y$, apply a second pulse of angle $\theta_2 = 1/y$ along the updated axis in Eq.~\eqref{eq:axis}, leaving uncertainty $z$ at cost $y\theta_2/2 = 1/2$. The resulting mean error is $\epsilon$ and the mean action is $(1 + q)/2$. Appendix~\ref{app:stop} proves uniqueness of $y$, optimality over all finite round counts, the strict inequality $A_{\mathrm r} < A_{\mathrm f}$, and the zero-error limit.
\end{proof}

\begin{table}[!htbp]
\caption{Optimal readout of a fair bit. $A$ is the minimum mean action and $N$ the minimum worst-case round count. Mean counts correspond to the constructions in Theorem~\ref{thm:decision}; dashes indicate infeasibility in finite rounds.}\label{tab:frontier}
\tableformat
\begin{tabular*}{\linewidth}{@{\extracolsep{\fill}}lccccccc@{}}
\toprule
& \textbf{Unrestricted} & \multicolumn{3}{c}{\textbf{Every prior}} & \multicolumn{3}{c}{\textbf{Current prior}}\\
\cmidrule(lr){3-5}\cmidrule(l){6-8}
\textbf{Target $\epsilon$} & $A$ & $A_{\mathrm f}$ & $N_{\mathrm f}$ & \textbf{Mean rounds} & $A_{\mathrm r}$ & $N_{\mathrm r}$ & \textbf{Mean rounds}\\
\midrule
$10\%$  & 0.46365 & 0.46365 & 1 & 1.000 & 0.46365 & 1 & 1.000\\
$7\%$   & 0.51763 & 0.53264 & 2 & 1.069 & 0.53095 & 2 & 1.062\\
$5\%$   & 0.55988 & 0.61357 & 2 & 1.282 & 0.60351 & 2 & 1.207\\
$1\%$   & 0.68523 & 0.87123 & 3 & 2.549 & 0.79859 & 2 & 1.597\\
$0.1\%$ & 0.75377 & 1.01892 & 5 & 4.409 & 0.88790 & 2 & 1.776\\
$0$     & 0.78540 & --- & --- & --- & 0.92435 & 2 & 2.000\\
\bottomrule
\end{tabular*}
\end{table}

For $0 < \epsilon < \epsilon_1$, the constructions average $N_{\mathrm f} - 1 + q$ and $1 + q$ rounds (Table~\ref{tab:frontier}), with $q$ under each rule. At $5\%$ error, continuation probability falls from $28.15\%$ to $20.70\%$. Rule~(ii) gives $x \simeq 0.45856$, $y \simeq 0.85341$, $z \simeq 0.33157$, and second pulse area $1/(2y) \simeq 0.58588$; conditional errors are $5.57\%$ on early stops and $2.83\%$ after continuation, averaging to $5\%$ under the mean-error constraint.

Two nonadaptive pulses at $5\%$ error (areas $1/2$ and $\tfrac{1}{2}\arccos(\sqrt{0.19}/c_0)$) with Helstrom readouts cost $0.67078$, so Rules~(i) and~(ii) save $8.53\%$ and $10.03\%$ (Table~\ref{tab:costs}).

Since the optima differ by $0.01006$ at $5\%$ error, tests should report uncertainties in both error and action. Observing $740$ errors in $18{,}500$ independent trials gives a one-sided $97.5\%$ Hoeffding bound~\cite{Hoeffding1963} of $0.04 + \sqrt{\ln 40/(2 \times 18{,}500)} < 0.05$. With a $97.5\%$ upper action limit ($\geq 95\%$ joint coverage), $0.61$ rules out Rule~(i), $0.57$ rules out both reset rules, and $0.48$ challenges Hypothesis~\ref{hyp:np} under Eq.~\eqref{eq:decision}.

\section{Discussion}\label{sec:discussion}

The joint angle extends energy-dispersion speed limits~\cite{Anandan1990,Margolus1998,Levitin2009,Deffner2017} to adaptive feedback and delayed detection~\cite{Garcia2019,Shettell2023}. Because Eq.~\eqref{eq:sum} bounds likelihood contrast before selecting a metric, it governs mutual information, decision error, and output-law synthesis together. One spin saves $13.2\%$ of the action for perfect discrimination at $1.06\%$ error. Tight mean budgets favor rare pulses via time-sharing, whereas RMS and peak bounds restore the single-spin frontier (Theorem~\ref{thm:rms}).

Theorem~\ref{thm:decision} clarifies why the two fresh-probe rules split below $\epsilon_1$. Every-prior calibration fixes per-round contraction at $c_0 = \cos 1$, making $N_{\mathrm f}$ diverge logarithmically as $\epsilon \downarrow 0$ while $A_{\mathrm f} \to 1/[2(1 - c_0)] \simeq 1.08767$. Current-prior calibration unlocks larger rotations as uncertainty drops, reaching $\pi/2$ at $h = 2/\pi$ for exact readout in two rounds. This optimum bounds the \emph{mean} error. Enforcing an error ceiling $\epsilon$ on every terminal record would exclude it.

Two effects show why covariance underdetermines readout gain: hidden flags alter higher cumulants~\cite{Norris2016,Sung2019}, and depolarization lowers signal at fixed coupling moments, as in mixed-state metrology~\cite{Braunstein1994,Toth2014}. Likewise, rare clicks match the Gaussian rate in $O(\delta)$ mean action, whereas reproducing both conditional increment laws requires $\Theta(\sqrt{\delta})$.

These theorems assume a fixed binary QND label, finite-dimensional apparatus, free local randomness, and ideal measurements. The action counts differential interaction dispersion, omitting detector work, heat, and full-trajectory costs~\cite{Landauer1961,Sagawa2009,Deffner2020}. Spin~\cite{Yoneda2020,Xue2020} and resonator~\cite{McClure2016,Gambetta2007} tests must verify reset fidelity, relaxation, and Eq.~\eqref{eq:povm}. Resolving Hypothesis~\ref{hyp:np} for a monitored cavity~\cite{Jin2026v2} requires a fixed memoryless port with finite $\Omega$ and nonzero rate, an independent $\tc$, and a bound over all admissible readouts.

\section{Conclusions}\label{sec:conclusion}

For adaptive binary QND readout with quantum memory from a common start, the sharp limit is $\cbin \simeq 0.92986$ nats per unit mean action (one spin, $1.06\%$ error), with $\Ain(s)$ accounting for delayed readout. Under half-unit fresh-probe caps, the limits drop to $\creset \simeq 0.84420$ (current prior) and $\cfair \simeq 0.83236$ (every prior). For a fair bit, we obtain the minimum mean action and worst-case rounds at every mean error target. Only current-prior calibration achieves zero error finitely (two rounds, action $\tfrac{1}{2} + \tfrac{\pi}{4}\cos 1 \simeq 0.92435$).

In continuous time, Eq.~\eqref{eq:matching} gives $\Cp \leq \cbin\Omega$ without an extra cutoff, while reproducing both conditional Gaussian increment laws raises the mean action from $O(\delta)$ to $\Theta(\sqrt{\delta})$. Whether $\Cp \leq \Omega$ holds across all memoryless ports with $\Omega\tc \leq 1/4$ remains open.

\Needspace{6\baselineskip}
\par\bigskip
\begingroup\small

\declaration{Funding}{This research was funded by the Natural Science Foundation of Hubei Province, grant number 2026AFB776.}
\declaration{Data Availability Statement}{All analytical derivations, closed-form expressions, and numerical verification procedures are provided in the article and Appendices~\textcolor{linkblue}{\ref{app:constants}--\ref{app:stop}}. No external datasets were generated or analyzed.}
\declaration{Acknowledgments}{The Nyquist--Planck hypothesis originated in an earlier preprint~\cite{Jin2026v2}. This work proves self-contained bounds for finite binary readout, Gaussian output costs, and optimal sequential resets.}

\endgroup

\Needspace{6\baselineskip}
\appendix
\linespread{1.06}\fontsize{9.8}{11.8}\selectfont
\setlength{\abovedisplayskip}{6.8pt plus 2pt minus 2pt}
\setlength{\belowdisplayskip}{6.8pt plus 2pt minus 2pt}
\setlength{\belowdisplayshortskip}{4.5pt plus 2pt minus 1pt}
\setcounter{equation}{0}
\renewcommand{\theequation}{A\arabic{equation}}
\renewcommand{\sectionprefix}{\appendixname~}
\renewcommand{\sectionfont}{\fontsize{11.6}{14}\selectfont}
\renewcommand*{\theHequation}{app.\arabic{equation}}
\renewcommand*{\theHtable}{app.\arabic{table}}

\section{Optimal Angles and Numerical Verification}\label{app:constants}

For equal priors, differentiating Eq.~\eqref{eq:D} gives
\begin{equation}\label{eq:derivs}
 J'(\theta) = \cos\theta\,\ath(\sin\theta), \qquad
 J''(\theta) = 1 - \sin\theta\,\ath(\sin\theta).
\end{equation}
The derivative of $2J(\theta)/\theta$ shares the sign of $\theta J'(\theta) - J(\theta)$, whose derivative $\theta J''(\theta)$ changes sign once from positive to negative on $(0,\pi/2)$. Starting at $0$ and tending to $-\ln 2$ at $\pi/2$, this difference has a unique interior root $\phist$:
\begin{equation}\label{eq:opt}
 \phist J'(\phist) = J(\phist), \qquad \phist = 1.3642084530\ldots,
\end{equation}
bracketed by sign changes at $1.36420$ and $1.36421$. Thus $2J(\theta)/\theta$ increases on $(0,\phist]$ and decreases on $[\phist,\pi/2]$, proving Eq.~\eqref{eq:envelope} and the monotonicity of the first branch of $R(\theta)$ in Eq.~\eqref{eq:R}.

On $(1,\pi/2]$, set $u = 1/\theta$, $v_0 = \cos\theta/\theta$, and $\beta_1 = \cos\theta + \theta\sin\theta$. Differentiating $R(\theta) = 2[F(u) - F(v_0)]$ gives
\begin{equation}\label{eq:N}
\begin{aligned}
 N(\theta) &= \frac{\theta^2}{2}R'(\theta) = \beta_1 F'(v_0) - F'(u),\\
 \theta^2 N'(\theta) &= \theta^3\cos\theta\,F'(v_0) - \beta_1^2 F''(v_0) + F''(u).
\end{aligned}
\end{equation}
From Eq.~\eqref{eq:Fprime}, $F''(u) = \sum_{n\geq 0}(1-u^2)^n/(2n+3)$ decreases strictly on $(0,1)$. On $(1,\pi/2)$, $v_0 \leq \cos 1 < 0.55$ and $u \geq 2/\pi$ yield $F'(v_0) < 0.80$, $F''(v_0) > 0.63$, $F''(u) < 0.56$, $\beta_1 > 1.38$, and $\theta^3\cos\theta \leq \theta^3(\pi/2-\theta) < 0.65$, so $\theta^2 N'(\theta) < 0.65(0.80) - 1.38^2(0.63) + 0.56 < -0.11$. Since $N(1) > 0.087$ and $N(\pi/2) < 0$, $R$ has a unique maximum at
\begin{equation}\label{eq:prioropt}
 \thr = 1.134388309098687\ldots, \qquad
 p_{\rm r} = \tfrac{1}{2}\!\left(1 - \sqrt{1 - 1/\thr^2}\right) = 0.26393819\ldots.
\end{equation}
Bisection certifies $\phist$, $\thr$, and Table~\ref{tab:cutoff}: for $q = 4k \leq 1$, $R_k(\theta) = (2/q)[F(q/\theta) - F(q\cos\theta/\theta)]$ on $[q,\pi/2]$ is a difference of convex functions (since $(\cos\theta/\theta)'' > 0$), so bounding the first by its chord and the second by its midpoint tangent on bisected subintervals brackets each maximum to five decimals. For Table~\ref{tab:frontier}, bisect $x(y) = c_0$ on $[2/\pi, 1]$ to obtain $y_* \simeq 0.90624456012$, and then bisect Eq.~\eqref{eq:two} on $[2/\pi, y_*]$. Appendix~\ref{app:stop} establishes monotonicity and optimality analytically.

\section{Likelihood Inequality for Unequal Priors}\label{app:prior}

Let $m = 2p-1$, $w = \sqrt{1-m^2} > 0$, and $\lambda = \cbin/2$. Relative to $Q = (P_+ + P_-)/2$, the branch densities are $1 \pm z$ and the mixture density is $1 + mz$, giving $I_p(X;r) = \Ezero\mathcal{L}_m(z)$ where
\begin{equation}\label{eq:Fm}
\begin{aligned}
 \mathcal{L}_m(x) &= \tfrac{1+m}{2}(1+x)\ln(1+x) + \tfrac{1-m}{2}(1-x)\ln(1-x)\\
                  &\quad - (1+mx)\ln(1+mx).
\end{aligned}
\end{equation}
At $m = 0$, $\mathcal{L}_0(x) = j(x) = \ln 2 - \Hb((1+x)/2)$. Put $x_* = \sin\phist$ and define
\begin{equation}\label{eq:linear}
 \Lambda(x) = x + j(x) - (1+x)\ln(1+x), \qquad \ell = \frac{\Lambda(x_*)}{x_*} = 0.26829834\ldots.
\end{equation}
Since $\Ezero z = 0$ and $\mathcal{L}_m(-x) = \mathcal{L}_{-m}(x)$, Eq.~\eqref{eq:prior} follows from proving
\begin{equation}\label{eq:tilt}
 \frac{\mathcal{L}_m(x)}{w} \leq \lambda\arcsin x - m\ell x, \qquad 0 \leq x \leq 1.
\end{equation}
Here $\ell$ matches the values and $m$-derivatives of both sides at $(m,x) = (0,x_*)$.

Differentiating Eq.~\eqref{eq:Fm} twice gives
\begin{equation}\label{eq:likelihoodd}
 \mathcal{L}_m''(x) = \frac{1-mx}{1-x^2} - \frac{m^2}{1+mx} = \frac{w^2}{(1-x^2)(1+mx)}.
\end{equation}
As $\mathcal{L}_m(0) = \mathcal{L}_m'(0) = 0$, integrating twice yields
\begin{equation}\label{eq:integral}
 \frac{\mathcal{L}_m(x)}{w} = \int_0^x \frac{x-u}{1-u^2}\,\frac{w}{1+mu}\,\dd u.
\end{equation}
Writing $w/(1+mu) = 1 - mu - m^2 D_0$ with $1 - w = m^2/(1+w)$ and $b_0 = m/(1+w)$ gives
\begin{equation}\label{eq:aux}
\begin{aligned}
 D_0 &= \frac{1/(1+w) - u^2}{1+mu}
 = \frac{1+b_0^2}{2}\!\left[1 - \frac{2u(u+b_0)}{(u+b_0)^2 + 1 - u^2}\right]\\
 &\geq \frac{1+b_0^2}{2}\!\left(1 - \frac{u}{\sqrt{1-u^2}}\right),
\end{aligned}
\end{equation}
using $(u + b_0 - \sqrt{1-u^2})^2 \geq 0$. Integrating $(x-u)/(1-u^2)$ against $1$, $u$, and $u/\sqrt{1-u^2}$ gives $j(x)$, $\Lambda(x)$, and $\arcsin x - x$. Define
\begin{equation}\label{eq:UVW}
 \mathcal{U}(x) = \lambda\arcsin x - j(x), \quad
 \mathcal{V}(x) = j(x) + x - \arcsin x, \quad
 \mathcal{W}(x) = \Lambda(x) - \ell x.
\end{equation}
Then $\mathcal{U} \geq 0$ by definition of $\lambda$, and $\mathcal{V} \geq 0$ since $\mathcal{V}'(x) = \ath x + 1 - (1-x^2)^{-1/2}$ increases and then decreases (as $\mathcal{V}''$ shares the sign of $\sqrt{1-x^2} - x$) with $\mathcal{V}(0) = 0$ and $\mathcal{V}(1) > 0$. Dropping $b_0^2 m^2\mathcal{V}/2 \geq 0$ reduces Eq.~\eqref{eq:tilt} to
\begin{equation}\label{eq:quad}
 \mathcal{U}(x) + m\mathcal{W}(x) + \tfrac{1}{2}m^2\mathcal{V}(x) \geq 0.
\end{equation}

Because $\mathcal{W}'(x) = -\ell - \tfrac{1}{2}\ln(1-x^2)$ increases with $\mathcal{W}(0) = \mathcal{W}(x_*) = 0$, we have $\mathcal{W} \leq 0$ on $[0,x_*]$. On $[0,1/2]$, using $m \leq 1$ and $\mathcal{V} \geq 0$ bounds the left-hand side below by $\mathcal{U}(x) + \mathcal{W}(x) = \lambda\arcsin x + (1-\ell)x - (1+x)\ln(1+x)$, whose second derivative $\lambda x/(1-x^2)^{3/2} - 1/(1+x)$ increases and stays negative at $1/2$; concavity with $\mathcal{U}(0)+\mathcal{W}(0) = 0$ and $\mathcal{U}(1/2)+\mathcal{W}(1/2) > 0.0007$ yields positivity.

On $[1/2,1]$, completing the square in $m$ shows that $2\mathcal{U}\mathcal{V} \geq \mathcal{W}^2$ suffices. Set $x = \sin t$, $u(t) = \mathcal{U}(\sin t) = \lambda t - J(t)$, $v(t) = \mathcal{V}(\sin t)$, and $r(t) = \mathcal{W}(\sin t)$, using $1.36420 < \phist < 1.36421$, $0.4649 < \lambda < 0.4650$, and $0.268 < \ell < 0.269$. On $[\pi/6,\pi/4]$, unimodal $J' > \lambda$ forces $u(t) \geq u(\pi/4) > 0.088$; endpoints give $v > 0.107$; and $\mathcal{W}$ minimizes at $x_0 = \sqrt{1-e^{-2\ell}} < 0.646$ with $\mathcal{W}(x_0) = x_0 - \ath x_0 > -0.13$, giving $2uv > 2(0.088)(0.107) > 0.13^2 > r^2$. On $[\pi/4,\pi/2)$, $u(\phist) = u'(\phist) = r(\phist) = 0$ and $|r'(t)| = |\cos t(\ell + \ln\cos t)| \leq \max\{\ell, e^{-1-\ell}\} < 0.29$, so $|r(t)| \leq 0.29|t-\phist|$. Writing Taylor's remainder as
\begin{equation}\label{eq:taylor}
 u(t) = (t-\phist)^2 K(t), \qquad
 K(t) = \int_0^1 (1-\tau)\,u''\!\big(\phist + \tau(t-\phist)\big)\,\dd\tau,
\end{equation}
monotonicity of $u''(t) = \sin t\,\ath(\sin t) - 1$ implies that $K$ increases. On $[\pi/4,\phist]$, $K \geq K(\pi/4) > 0.25$ and $v > 0.19$; on $[\phist,\pi/2)$, $K \geq u''(\phist)/2 > 0.60$ and $v > 0.12$. Both cases give $2Kv > 0.29^2$, so $2uv \geq r^2$ (with equality at $\phist$ and continuity at $\pi/2$).

\Needspace{6\baselineskip}
\section{Current-Prior Optimality for All Error Targets}\label{app:stop}

\emph{Determining the two branches.} Write $\alpha = \pi/2$, $r = 1/\alpha$, $\mathcal{E}(h) = -d(h)$, and $H(v) = \mathcal{E}(f(v))$ for $r \leq v \leq 1$. Stopping at $h$ gives Bayes error $(1 + \mathcal{E}(h))/2$; a full half-unit spin pulse at $v$ followed by Eq.~\eqref{eq:axis} leaves $f(v)$. For fixed $0 < q < 1$, substituting $x = (c_0 - qy)/(1 - q)$ into $(1 - q)\mathcal{E}(x) + qH(y)$ gives derivative $q[H'(y) - \mathcal{E}'(x)]$, matching Eq.~\eqref{eq:currentsolve}. Putting $t = 1/v$ gives
\begin{equation}\label{eq:curvature}
 f' = \cos t + t\sin t, \qquad ff'' = -t^2\cos^2 t, \qquad
 H'' = \frac{(f')^2 + ff''(1 - f^2)}{(1 - f^2)^{3/2}} > 0.
\end{equation}
Since $\cos t + t\sin t$ increases on $[1, \alpha]$, we have $1 < f' \leq \alpha$ and $t\cos t \leq \sin t \leq 1$. Because $H'(r) = 0$ and $H'(1) = \mathcal{E}'(c_0)f'(1) > \mathcal{E}'(c_0)$, $\mathcal{E}'(x) = H'(y)$ defines a strictly increasing $x(y)$ with $x(y_*) = c_0$ at a unique $y_* \in (r, 1)$. For $r < y < y_*$, $f'(y) > 1$ implies $0 < z < x < c_0 < r < y$, with $x, z$ increasing and $q$ strictly decreasing. Since $d(x) < d(z)$, the left-hand side of Eq.~\eqref{eq:two} decreases strictly from $1$ to $\sin 1$, proving existence and uniqueness for $0 < \epsilon < \epsilon_1$.

\emph{A lower bound valid for any number of rounds.} Fix this solution and define
\[
 T(h) = \mathcal{E}(x) + s(h - x), \qquad M = T(y) - H(y), \qquad f(u) = x.
\]
Then $y < u < 1$. By tangency, $T \leq \mathcal{E}$ on $[0, 1]$ and $T \leq M + H$ on $[r, 1]$, with equality at $x$ and $y$. Because $v - f(v)$ decreases strictly,
\begin{equation}\label{eq:Mbounds}
 s(1 - c_0) < s(u - x) = T(u) - H(u) \leq M \leq T(y) - T(z) = s(y - z) \leq sr,
\end{equation}
so $M > 0$. Define the convex nondecreasing potential $V = \max\{V_0, L\}$ by
\begin{equation}\label{eq:potential}
 V_0(h) = \begin{cases}\mathcal{E}(h), & h \leq x,\\ T(h), & h > x,\end{cases}
 \qquad L(h) = T(c_0) + M - \alpha s(1 - h).
\end{equation}
The slopes of $V_0$ match at $x$. Since $f' \leq \alpha$ implies $f(1) - f(v) \leq \alpha(1 - v)$, we have
\begin{equation}\label{eq:tail}
 L(v) \leq M + T(f(v)) \leq M + H(v), \qquad r \leq v \leq 1.
\end{equation}
At $y$ the second inequality is strict since $z < x$, so $L(y) < T(y)$ and $L$ has slope $\alpha s > s$; hence $V = V_0$ on $[0, y]$, $V(c_0) = T(c_0)$, and Eq.~\eqref{eq:Mbounds} gives $V(1) = L(1) > T(1)$. Also $V \leq \mathcal{E}$: for $y \leq v < 1$, $t\cos t \leq \sin t$ yields $ff' = v\cos t(\cos t + t\sin t) \leq v$ and $H' = ff'/d(f) \leq \mathcal{E}'(v)$, so integrating from $M + H(y) = T(y) \leq \mathcal{E}(y)$ proves the claim via Eq.~\eqref{eq:tail} and continuity at $1$.

\emph{One round.} For $0 \leq h \leq 1$, $0 \leq \theta \leq \alpha$, and $h\theta \leq 1$, we claim
\begin{equation}\label{eq:potentialstep}
 V(h) - V(h\cos\theta) \leq Mh\theta.
\end{equation}
For $h > 0$, dividing by $h$ gives $\int_{\cos\theta}^1 V'(hv)\,\dd v$, nondecreasing in $h$ by convexity, so it suffices to check the largest allowed $h$ per $\theta$ ($h = 0$ is immediate).

For $0 \leq \theta \leq 1/2$, set $h = 1$. Since $V \geq L$,
\[
 V(1) - V(\cos\theta) \leq \alpha s(1 - \cos\theta) \leq \alpha s\theta^2/2 \leq (\pi/8)s\theta \leq M\theta.
\]
For $1/2 \leq \theta \leq 1$, set $h = 1$. Concavity gives $\cos\theta - c_0 \geq 2(\cos(1/2) - c_0)(1 - \theta) \geq r(1 - \theta)$, so $V \geq T$ and Eq.~\eqref{eq:Mbounds} give $V(1) - V(\cos\theta) \leq M - s(\cos\theta - c_0) \leq M\theta$. Both bounds follow from $\cos(1/2) \geq 7/8$, $c_0 \leq 13/24$, and $3 < \pi < 22/7$.

For $1 < \theta \leq \alpha$, set $h = 1/\theta \geq r > x$, so $h\cos\theta = f(h)$ and Eq.~\eqref{eq:tail} yields $L(h) \leq M + V(f(h))$. If $h \leq u$, then $f(h) \leq x$ and $T(h) \leq M + H(h) = M + V(f(h))$; if $h \geq u$, then $T(h) - T(f(h)) = s(h - f(h)) \leq s(u - x) \leq M$, proving Eq.~\eqref{eq:potentialstep}.

\emph{Summation and strict comparison.} Jensen's inequality and Eq.~\eqref{eq:bh} give $\E[V(h')\given R] \geq V(h\cos\theta)$, bounding the expected drop by $2Ma$ via Eq.~\eqref{eq:potentialstep}. Padding early stops and summing with $V \leq \mathcal{E}$ and mean error at most $\epsilon$ yields
\begin{equation}\label{eq:dualvalue}
 2MA_{0,t} \geq V(1) - \E V(h_{\rm end}) \geq V(1) - (2\epsilon - 1) = M(1 + q),
\end{equation}
since $T(c_0) = (1 - q)\mathcal{E}(x) + q[M + \mathcal{E}(z)] = 2\epsilon - 1 + qM$. This proves optimality.

Let $v_0 \in (y, 1)$ be where the slope of $V$ jumps from $s$ to $\alpha s$. For $0 < h < 1$, $V'(hv) \leq s < \alpha s = V'(v)$ on $v_0 < v < \min\{1, v_0/h\}$. Since $c_0 < v_0$, the integral at $\theta = 1$ lies strictly below its value at $h = 1$, making Eq.~\eqref{eq:potentialstep} strict. As the longer path in Rule~(i) has positive probability and uses $\theta = 1$ at $0 < h < 1$ in round two, Eq.~\eqref{eq:dualvalue} is strict there, proving $A_{\mathrm r} < A_{\mathrm f}$ for $0 < \epsilon < \epsilon_1$.

\emph{Endpoints.} As $\epsilon \downarrow 0$, $y \to r$, $x, z \to 0$, and $q \to \alpha c_0$. Every zero-error strategy meets all positive error targets and costs at least $(1 + \alpha c_0)/2$, attained in Table~\ref{tab:frontier}: after a Helstrom round at $\theta_1 = 1$ ($h = c_0 < r$), a second spin at $\theta_2 = \alpha$ gives zero error at cost $\alpha c_0/2 < 1/2$. Equivalently, Eq.~\eqref{eq:povm} applies at $x = 0$, $y = r$; continuing only at $r$ costs $1/2$ there, matching the mean action in $1 + \alpha c_0$ mean rounds. As $\epsilon \uparrow \epsilon_1$, $q \to 0$ and the minimum tends to $1/2$.\hfill$\square$

\end{document}